\PassOptionsToPackage{numbers,sort&compress}{natbib}
\documentclass[graybox, envcountchap, natbib]{svmult}

\usepackage[T1]{fontenc}     %
\usepackage{mathptmx}        %
\usepackage{amsmath}
\usepackage{amssymb}
\usepackage{bm}              %
\usepackage{color}
\usepackage{helvet}
\usepackage{courier}
\usepackage{makeidx}
\usepackage{graphicx}
\usepackage{subfig}
\usepackage{array}        %
\usepackage{multicol}
\usepackage[bottom]{footmisc}
\usepackage{hyperref}
\hypersetup{colorlinks=true,urlcolor=blue,citecolor=blue,linkcolor=black}
\usepackage[misc]{ifsym}
\usepackage{aas_macros}      %

\newcommand{\rs}{R_{\rm S}}
\newcommand{\risco}{r_{\rm ISCO}}

\newcommand{\rmd}{{\rm d}}
\renewcommand{\vec}[1]{\bm{#1}}
\newcommand{\uvec}[1]{\hat{\bm{#1}}}
\newcommand{\artpol}{\textsc{artpol}}

\newcolumntype{L}[1]{>{\raggedright\arraybackslash}p{#1}}

\makeindex

\begin{document}

\title*{Analytical models of X-ray polarization from accreting compact objects}
\subtitle{Local emission, source geometry and relativistic transport}
\titlerunning{Analytical models of X-ray polarization}
\author{Vladislav Loktev}
\authorrunning{Loktev}
\institute{Vladislav Loktev (\Letter) \at Newcastle University, Newcastle upon Tyne, UK, \email{loktev.astro@gmail.com}}

\maketitle

{\let\thefootnote\relax\footnotetext{Invited chapter for the edited book \emph{X-ray Polarimetry: Detection, Observations, Modeling and the Future} (Eds.\ Honghui Liu and Adam Ingram), Springer Singapore, expected in 2026.}}

\abstract{An analytic polarization model turns a local emission law into an observed polarization spectrum by two operations: an integration over the geometry of the source and a transport of the Stokes vector through the curved spacetime around the compact object.
This chapter sets out that calculation in the form in which it is used to model data from the \textit{Imaging X-ray Polarimetry Explorer} (IXPE).
We treat three steps of the calculation separately: the local polarization of whatever radiative mechanism dominates at a given energy, written in the frame comoving with the emitting matter; the integration of that local signal over a geometrically defined source; and the relativistic rotation and redshift of the radiation on its way to the observer.
We give the local Stokes vectors for electron scattering in a disk atmosphere, Comptonization in static and outflowing coronae, reflection and wind scattering, and synchrotron emission.
We set up the disk integration and the analytic description of orbital modulation by scattering, and give the explicit position-angle rotation formulae, with a sketch of their derivation, that let the transport step be evaluated without tracing geodesics. 
{We use the analytic ray-tracing technique \artpol\ as the worked example, because each step is visible in it and it is fast enough for direct fitting, and we state where it is accurate and what it leaves out.}
}

\section{Introduction}
\label{sec:intro}

X-ray polarimetry became a working observational tool with the launch of IXPE \citep{Weisskopf2022}.
Degree and angle of linear polarization are now measured for accreting black holes \citep{Krawczynski22,Ratheesh2024}, neutron stars \citep{Doroshenko2022,Farinelli2023}, and active galactic nuclei \citep{Marinucci2022,Gianolli2023}.
A model is needed to interpret a measured pair $(p,\chi)$ of polarization degree (PD) and position angle (PA), or better an energy-resolved set $p(E),\chi(E)$, in terms of the geometry of the flow and the physical parameters of the system, such as the spin of the black hole or the structure of the magnetic field.

Reflection features, the shape of the thermal continuum and the timing signatures carry imprints of the geometry and of the strong-gravity environment, and the continuum-fitting and reflection methods extract spin from them \citep{McClintock14,Reynolds2021,Bambi2021}.
A flux spectrum does not give the orientation of the source on the sky, for example its position angle relative to the radio jet, and it often cannot separate configurations that reproduce the same spectral shape with different combinations of components.
Polarization adds a degree and an orientation at every energy, and a model tuned to the spectrum is not guaranteed to reproduce the accompanying Stokes parameters.

A physical picture can be connected to a polarization measurement in three ways.
In the first, photon trajectories are integrated through a fully specified, often time-dependent flow, and the polarization is carried along each geodesic, as in the Monte Carlo and GRMHD-based codes of Chapters~9, 10 and~13.
These codes are needed when the geometry is three-dimensional, optically thin or dynamic, and they are expensive, both in run time and in the effort needed to see why a result came out as it did. {In the second, the relativistic transport is precomputed once for a given spacetime and disk geometry, and the local emission is left free} (the \textsc{kyn} models of Chapter~8). {In the third, which is the subject of this chapter, the source is kept simple:} a few geometric elements, a local emission law in closed form, and a Stokes integral evaluated with approximations chosen so that the whole calculation runs in well under a second.

A fully analytic model cannot describe a clumpy corona or a turbulent disk atmosphere unless through simplifying assumptions and averaged properties.
It evaluates, however, in tens of milliseconds per polarized spectrum.
A spectro-polarimetric fit re-evaluates the model at every trial parameter set, whether by the Levenberg--Marquardt minimization that XSPEC uses by default or by a Monte Carlo exploration of the posterior, and the latter needs $10^5$--$10^6$ evaluations.
The analytic form also keeps the dependence on each parameter visible, so one can tell whether a feature of the predicted $p(E)$ comes from inclination, spin or the local emission law.

{The analytic methods go back to \citet{Chandrasekhar1946}, who formulated the transfer problem with polarization}.
\citet{Chandrasekhar1947} and \citet{sob49,Sobolev1963} then solved it for a semi-infinite electron-scattering atmosphere and obtained the polarization of the emergent radiation as a function of the viewing angle.
This result is still the standard local model for Thomson-dominated emission (Section~\ref{ssec:chandra}).
\citet{Rees1975} applied that result to an accretion disk in the Newtonian limit.
The relativistic corrections (Doppler boosting, aberration, gravitational redshift and the rotation of the polarization plane) were added in 1977.
\citet{Pineault1977pol_schw} computed the rotation for a point source orbiting a Schwarzschild hole.
\citet{StarkConnors1977} showed that these effects change the polarization of a Kerr disk completely, and \citet{ConnorsStark1977} then used the Walker--Penrose constant to obtain the rotation along any ray in closed form;
\citet{PineaultRoeder1977kerr_analyt} worked out the geometrical optics of the Kerr metric.
\citet{ConnorsPiranStark1980} gave the energy-resolved predictions for a Kerr disk, and \citet{LaorNetzerPiran1990} extended them to disks with absorption.
\citet{AgolKrolik2000} estimated the polarization of returning radiation, and \citet{Dovciak2004pol} that of reflection from a lamp-post source.
Later work added finite atmospheres in Kerr \citep{Dovciak2008}, returning radiation with multiple scatterings \citep{SchnittmanKrolik2009}, and fast tabulated and analytic transport for fitting \citep{LiNarayanMcClintock2009,Loktev2024}.

{Whatever the mechanism and the geometry, we split an analytic polarization calculation into three steps.}

\begin{enumerate}
\item[Step 1.] The local Stokes vector: the polarization produced by the dominant mechanism at the point of emission or last scattering, written in the comoving frame as a function of the local emission angle (and energy).
\item[Step 2.] The geometric integration: the sum of the local signal over the emitting surface or volume, with each element presenting its own viewing angle and its own projected orientation on the sky.
\item[Step 3.] The relativistic transport: the Doppler shift, aberration and rotation of the polarization plane that carry the Stokes vector from each element to the observer through the curved spacetime.
\end{enumerate}

{We discuss them in Sections~\ref{sec:local}, \ref{sec:geometry} and~\ref{sec:transport}, respectively.
For the local models we start from the single-scattering result that fixes the sign of the polarization in most mechanisms.
For the integration we go from the flat disk to slabs, funnels and warped geometries, and include the orbital modulation produced by scattering in a binary and the degeneracies that remain after the integration.}
For the transport we compare tracing geodesics with the explicit rotation formulae used in \artpol\ and state where the latter hold. {In Section~\ref{sec:examples} we run a thermal disk through all three steps and compare it with the IXPE soft states and the way they are fitted, and in Section~\ref{sec:outlook} we list open problems.}

We use $I,Q,U$ for the Stokes parameters (the mechanisms considered here produce no circular polarization and vacuum transport does not generate it, so we drop $V$), $p$ for the polarization degree (PD, often written $\Pi$, for example in blazar studies), $\chi$ for the position angle (PA, also written EVPA elsewhere in this volume), $\tau$ for optical depth, $i$ for inclination, $d$ for the distance, $r=R/\rs$ for the Boyer-Lindquist radius in units of the Schwarzschild radius $\rs=2GM/c^2$, and $a$ for the dimensionless spin.\footnote{Other chapters of this volume use $r_{\rm g}=GM/c^2$.
Here $r=1$ is $2r_{\rm g}$; the innermost stable circular orbit (ISCO) runs from $r=3$ ($6r_{\rm g}$) at $a=0$ to $r=0.5$ ($r_{\rm g}$) at $a=1$.}
Primed quantities are measured in the comoving frame.

\section{Local polarization mechanisms}
\label{sec:local}

For each mechanism we need the Stokes vector that a single element of emitting matter sends out, in its own comoving frame and before any geometric integration or relativistic transport: an emission-angle dependence of the intensity, a polarization degree and a local position angle.
The radiative mechanisms are discussed at more length in Chapter~1, and we keep only what the integration and transport of Sections~\ref{sec:geometry} and~\ref{sec:transport} need.

We write the local Stokes vector as
\begin{equation}
\label{eq:localstokes}
\vec{I}'_{E'}(\zeta') =
\begin{bmatrix} I'_{E'} \\ Q'_{E'} \\ U'_{E'} \end{bmatrix}
= \frac{1}{\pi}\,F_{E'}\,a_{\rm loc}(\zeta')
\begin{bmatrix} 1 \\ p_{\rm loc}(\zeta')\cos 2\chi_0 \\ p_{\rm loc}(\zeta')\sin 2\chi_0 \end{bmatrix},
\end{equation}
where $E'$ is the comoving photon energy, $\zeta'$ the angle between the photon and the local surface normal, $F_{E'}$ the emitted flux, $a_{\rm loc}(\zeta')$ the angular (limb-darkening) law, $p_{\rm loc}(\zeta')$ the local PD, and $\chi_0$ the local PA, measured in the comoving basis defined in Section~\ref{ssec:frames} (Eq.~\ref{eq:combasis}).
The angular law is normalized so that $2\int_0^1 a_{\rm loc}(\zeta')\cos\zeta'\,\rmd\cos\zeta'=1$, which makes $F_{E'}$ the flux emitted through a unit area of the surface.
For a plane-parallel atmosphere the radiation field is axisymmetric about the local normal, so $U'$ vanishes in this basis and the local polarization is one number $p_{\rm loc}(\zeta')$ and a sign.
The subsections below specify $a_{\rm loc}$, $p_{\rm loc}$ and $\chi_0$ mechanism by mechanism.
Synchrotron emission (Section~\ref{ssec:synchrotron}) does not fit this form and needs a different local vector.
Table~\ref{tab:local} summarizes the results.

\begin{table}[t]
\caption{Local polarization models assembled in this section. Each one supplies
the angular pattern, a local polarization degree, and a local position angle for
the comoving Stokes vector of Eq.~\eqref{eq:localstokes}. ``Parallel'' and
``perpendicular'' refer to the local surface or slab plane; once integrated over
a disk, polarization parallel to the surface lies in the disk plane on the sky,
perpendicular to the projected disk axis.}
\label{tab:local}
\begin{tabular}{L{2.9cm}L{6.5cm}L{1.3cm}}
\hline\noalign{\smallskip}
Mechanism & Local PD and orientation & Section \\
\noalign{\smallskip}\hline\noalign{\smallskip}
Single scattering & Sign set by the anisotropy of the incident field. Up to $100\%$ at $90^\circ$ for a beam. & \ref{ssec:single} \\
\noalign{\smallskip}\hline\noalign{\smallskip}
Electron-scattering atmosphere (thermal disk) & $p_{\rm es}(\zeta')\le11.7\%$, parallel to the surface. A layer with $\tau\lesssim1$ or absorption can change both. & \ref{ssec:chandra} \\
\noalign{\smallskip}\hline\noalign{\smallskip}
Plunging region & Chandrasekhar law assumed. Bulk Comptonization gives up to $7$--$8\%$ near edge-on. & \ref{ssec:plunge} \\
\noalign{\smallskip}\hline\noalign{\smallskip}
Comptonization, static slab & Sign set by scattering order. Up to $\approx25\%$ edge-on for $\tau_{\rm T}\approx0.5$, a few per cent at intermediate $i$. Reduced by thermal electron motion. & \ref{ssec:compton} \\
\noalign{\smallskip}\hline\noalign{\smallskip}
Comptonization, outflowing slab & Along the slab normal once higher orders dominate, for $\beta_0\gtrsim0.4$. & \ref{ssec:compton} \\
\noalign{\smallskip}\hline\noalign{\smallskip}
Reflection and winds & Single scattering and a nearly energy-independent PD where the albedo is low; lower PD as the albedo approaches unity. Perpendicular to the scattering plane. & \ref{ssec:reflection} \\
\noalign{\smallskip}\hline\noalign{\smallskip}
Fluorescence line & Unpolarized at emission. Dilutes the continuum. & \ref{ssec:reflection} \\
\noalign{\smallskip}\hline\noalign{\smallskip}
Synchrotron & At most $(s+1)/(s+7/3)$, perpendicular to the projected comoving field. Depends on the angle between $\uvec{k}'$ and $\vec{B}'$, not on a surface angle. & \ref{ssec:synchrotron} \\
\noalign{\smallskip}\hline
\end{tabular}
\end{table}

\subsection{Single electron scattering and the sign of the polarization}
\label{ssec:single}

Almost every mechanism in this section reduces to Thomson scattering, and the sign of the polarization it produces is set by the anisotropy of the radiation field being scattered.
A single scattering of a beam of unpolarized light through an angle $\theta$ gives
\begin{equation}
\label{eq:thomsonpol}
p(\theta) = \frac{1-\cos^2\theta}{1+\cos^2\theta},
\end{equation}
zero in the forward and backward directions and $100\%$, perpendicular to the scattering plane, at $\theta=90^\circ$ \citep{Cha60,RL79}.
For an unpolarized radiation field $I(\mu)$ that is axially symmetric about the local normal, the azimuth-averaged Rayleigh matrix \citep{Cha60} gives the once-scattered Stokes parameters at $\mu=\cos\zeta'$ (all directions in the atmosphere are comoving, so we drop the prime on $\mu$),
\begin{equation}
\label{eq:moments}
I_1(\mu)\propto(3-\mu^2)\,J+(3\mu^2-1)\,K,\qquad
Q_1(\mu)\propto(1-\mu^2)\,(J-3K),
\end{equation}
where $J=\tfrac12\int_{-1}^{1}I(\mu)\,\rmd\mu$ and $K=\tfrac12\int_{-1}^{1}I(\mu)\mu^2\,\rmd\mu$, and $Q_1>0$ means an electric vector in the meridional plane.
An isotropic field ($K=J/3$) {produces no polarization}.
A field peaked along the normal ($K>J/3$) gives $Q_1<0$, polarization parallel to the surface; a beam along the normal recovers Eq.~\eqref{eq:thomsonpol}.
A field concentrated along the plane ($K<J/3$) gives polarization along the projected normal, at most $Q_1/I_1=1/3$ at grazing angles.

In the upper layers of a thick atmosphere the field is peaked along the normal, which gives the sign of the Chandrasekhar result (Section~\ref{ssec:chandra}). {In a slab corona fed from below, the seed photons scattered for the first time form a field peaked along the normal}, from the limb darkening of the disk and the attenuation of grazing seed photons in the slab ($K>J/3$), {while the photons scattered in later orders form a field already concentrated along the slab ($K<J/3$).
This is why the sign of the polarization changes with scattering order} (Section~\ref{ssec:compton}).
An outflow aberrates the seed field in the comoving frame toward the slab plane, which lowers $K/J$ and can turn first-order scattering to the perpendicular orientation \citep{Beloborodov98pol}.

\subsection{Thomson scattering: the Chandrasekhar--Sobolev atmosphere}
\label{ssec:chandra}

The reference case is a plane-parallel, semi-infinite atmosphere in which photons random-walk by electron scattering before escaping.
\citet{Chandrasekhar1947} and \citet{sob49,Sobolev1963} solved the polarized transfer problem exactly; the solution is set by Chandrasekhar's $H$-functions, and the escaping radiation is polarized in the plane of the surface (the electric vector parallel to the surface, perpendicular to the meridional plane formed by the normal and the photon direction).
The PD runs from zero for a photon leaving along the normal to $11.7\%$ at grazing emission.

Inside an integral it is more convenient to replace the tabulated $H$-functions by accurate closed-form fits, as is done in \artpol\ and similar codes.
The angular dependence of the emergent intensity is represented by \citep{NP18,PMN18}
\begin{equation}
\label{eq:aes}
a_{\rm es}(\zeta') = \frac{60}{143}\left(1 + 2.3\cos\zeta' - 0.3\cos^2\zeta'\right),
\end{equation}
which reproduces the exact emergent intensity to better than $2\%$ and obeys the normalization stated below Eq.~\eqref{eq:localstokes} (the angle average of $a_{\rm es}$ is $0.86$).
The PD is \citep{VP04}
\begin{equation}
\label{eq:pes}
p_{\rm es}(\zeta') = 0.1171\,\frac{1-\cos\zeta'}{1+3.582\cos\zeta'} ,
\end{equation}
with the local PA fixed at $\chi_0 = \pi/2$ (i.e. $Q'<0$, polarization parallel to the surface).
Equation~\eqref{eq:pes} reproduces the exact values \citep[Table~XXIV]{Cha60} to within $0.5\%$ in absolute PD.
It is high by up to about $0.4\%$ near the limb and low by $0.1$--$0.17\%$ at $\cos\zeta'=0.3$--$0.6$, which is the size of the transport errors of Section~\ref{ssec:artpol}, so a fit to the brightest sources should use the tabulated values.
Equations~\eqref{eq:aes} and~\eqref{eq:pes} are the default local model for a scattering-dominated disk, and the input to the worked calculation of Section~\ref{sec:examples}.

The $11.7\%$ limit holds for a conservative, semi-infinite atmosphere with deep sources, that is, with no emission in the scattering layer and all the flux supplied from below, as in a disk heated near its midplane.
In a scattering layer of finite depth the limb value can be exceeded, and for $\tau\lesssim1$ the polarization turns to lie along the projected normal \citep{PhillipsMeszaros1986,ST85,Dovciak2008}, because in a thin layer the photons moving along the plane stay longest and are scattered most, so the diffuse field is concentrated along the plane (Section~\ref{ssec:single}); for $\tau\gtrsim5$ the Chandrasekhar result is recovered.
Even without absorption the local PD depends on energy if the temperature changes with depth.
In a slab whose temperature rises toward the mid-plane, harder photons are emitted deeper, see a field closer to that of deep sources, and emerge more strongly polarized parallel to the surface, while softer photons, produced throughout a thin slab, can be polarized along the normal.
The PD parallel to the surface therefore grows with energy.
\citet{Losob82} computed this for a finite slab with bremsstrahlung sources and used it to interpret the rise of the polarization of Cygnus~X-1 and Scorpius~X-1 between 2.6 and 5.2~keV measured by OSO-8.
True absorption acts in two ways, depending on whether the absorbed energy is re-emitted at the same energy within the layer \citep{AgolBlaesIonescuZanetti1998}.
Each scattering destroys a photon with probability $1-\lambda$, where $\lambda=\sigma_{\rm es}/(\sigma_{\rm es}+\kappa_{\rm abs})$ is the single-scattering albedo at that energy, so photons that diffuse up from depth along long paths of many scatterings are lost first.
If the absorbers do not re-emit at that energy, as for partially ionized metals in the cooler upper layers, the surviving photons are those that rose nearly along the normal.
The field below the surface is then more strongly peaked along the normal, its last scattering toward an inclined observer is closer to $90^\circ$, and the PD rises above the conservative value \citep{Losob79,Losob81,Taverna2021,Marra2025}.
If the absorbing layer instead emits thermally at the same energy, the new photons are unpolarized and lower the PD.
This approximation underlies the reduction of the local PD by the ratio of scattering to total opacity in \citet{LiNarayanMcClintock2009}.
Photoionization at inner-disk temperatures removes much of the enhancement \citep{Marra2025}.
These partially ionized atmospheres exist only as tables, and they replace Eqs.~\eqref{eq:aes}--\eqref{eq:pes} in the integral of Section~\ref{sec:geometry} without other changes.
Such atmospheres have been invoked to explain the high PD of 4U~1630$-$47, which rises with energy \citep{Ratheesh2024}.

Magnetic fields change the picture in two ways.
In a strongly magnetized atmosphere the normal modes are the linearly polarized X and O modes, with very different opacities, and vacuum birefringence in the magnetosphere keeps the polarization following the local field out to the polarization-limiting radius \citep{HeylShaviv2002}, so the emergent PA traces the field geometry rather than the scattering plane.
This regime is discussed in the magnetic-field chapter (Chapter~6).
In a disk atmosphere the fields are far weaker, but Faraday rotation per unit optical depth can still be of order unity near the thermal peak, which lowers the local PD at and below the peak, because the rotation per unit optical depth scales as $E^{-2}$ and photons last scattered at different depths are rotated by different angles, so their contributions partly cancel.
The effect was first worked out for magnetized electron-scattering atmospheres by \citet{Silantev2002} and \citet{AgolBlaesIonescuZanetti1998}, and \citet{Davis2009} computed it for fields close to those of shearing-box simulations. {Eqs.~\eqref{eq:aes}--\eqref{eq:pes} are valid only if this internal rotation is small.}

\subsection{The thermal accretion disk}

A blackbody is unpolarized; the polarization is imprinted by electron scattering in the disk atmosphere.
A geometrically thin, optically thick disk \citep{S73,NT73} therefore radiates as a sum of local atmospheres, one per annulus, each described by Eqs.~\eqref{eq:aes}--\eqref{eq:pes} and weighted by the local flux.
Each ring emits a diluted blackbody at the local effective temperature, $F_{E'}=(\pi/f_{\rm col}^4)\,B_{E'}(f_{\rm col}T_{\rm eff})$, with a color correction $f_{\rm col}\simeq1.7$ \citep{ST95}, and the temperature profile
\begin{equation}
\label{eq:temp}
T_{\rm eff}^4(r) = T_*^4\,\frac{f(r,a)}{r^3},
\qquad
T_*^4 = \frac{3GM\dot M}{8\pi\sigma_{\rm SB}\rs^3},
\end{equation}
where $f(r,a)$ carries the inner boundary condition and the relativistic corrections (\citealt{PT1974};
Eq.~3.191 of \citealt{KFM08}).
In the Newtonian limit with the inner edge at $r=3$ (that is $6r_{\rm g}$), $f(r)=1-\sqrt{3/r}$, which vanishes at the inner edge; $T_{\rm eff}$ peaks at $r=49/12\approx4.1$.
The spin enters through $f(r,a)$, through the ISCO radius that sets the lower limit of the disk, and, once the transport is included, through the orbital velocity and the redshift (Section~\ref{ssec:artpol}).

The Novikov--Thorne profile is far from the only possibility.
A torque at the inner edge raises the dissipation near the ISCO \citep{AgolKrolik2000}.
Near and above the Eddington rate, advection makes the disk slim, flattens the temperature profile of the inner disk and moves part of the emission inside the ISCO \citep{A88,Sadowski2009}.
The color correction itself depends on the accretion rate \citep{ST95}.
It comes from absorption and Compton scattering in the atmosphere, which the conservative local model of Eqs.~\eqref{eq:aes}--\eqref{eq:pes} leaves out, and both make the local PD depend on energy (Section~\ref{ssec:chandra};
\citealt{Marra2025}).
As long as the radiation emerges from an optically thick, scattering-dominated atmosphere, Eqs.~\eqref{eq:aes}--\eqref{eq:pes} still apply ring by ring, and only $T_{\rm eff}(r)$, $f_{\rm col}$ and, for a slim disk whose surface is no longer in the equatorial plane, the local viewing angle change.
A hot, optically thin flow, such as an advection-dominated accretion flow \citep{NY95b}, has no such atmosphere, and its polarization is that of Comptonization (Section~\ref{ssec:compton}).

Without relativity the disk-integrated PD equals the local value at the inclination, $p_{\rm es}(i)$, about $4.5\%$ at $i=75^\circ$ and approaching $11.7\%$ at grazing incidence, with the PA perpendicular to the projected disk axis \citep{Cha60,Rees1975}, for the reason given in Section~\ref{ssec:flatdisk}.
Relativistic rotation lowers the PD and adds an energy dependence \citep{ConnorsPiranStark1980,Dovciak2008,LiNarayanMcClintock2009,SchnittmanKrolik2009}. {In Section~\ref{sec:examples} we compare this baseline with the soft-state polarization of black-hole binaries measured by IXPE.}

\subsection{The plunging region}
\label{ssec:plunge}

Inside the ISCO the Novikov--Thorne solution stops applying.
Matter leaves the circular orbits and follows a near-geodesic plunge.
Near the ISCO the motion is still mostly azimuthal, and the radial velocity grows inward, which changes the aberration and therefore the run of the position angle over the region.

Analytic models of the intra-ISCO thermodynamics \citep{MummeryBalbus2023,Mummery2024}, tuned to reproduce GRMHD simulations \citep{Zhu2012}, give a hot, small quasi-blackbody component and, in extreme cases, a weak power-law tail.
\citet{Mummery2024} show that for accretion rates above $\dot M\sim10^{-3}L_{\rm Edd}/c^2$ the plunging fluid remains optically thick to electron scattering, and they stress that it can be photon-starved, with color corrections growing rapidly inward.
The intra-ISCO emission is most detectable at low spin. {One may assume that the optically thick plunging fluid keeps the Chandrasekhar law in its comoving frame, because the emergent angular and polarization pattern of this fluid has not been calculated.
If the fluid is photon-starved, the assumption may not hold.}
Bulk Comptonization by the infalling plasma gives a different local model, with an unresolved PD of up to $7$--$8\%$ near edge-on \citep{Chan2025}.

{Inside the ISCO the transport is harder to treat than the local emission.}
Equation~\eqref{eq:bending} of Section~\ref{ssec:artpol} is undefined inside $r=1$ ($2r_{\rm g}$) and reliable inside $r=1.5$ only for near-radial photons, while the horizon of a spinning hole lies below $r=1$.
The rotation formulae as printed there assume a purely azimuthal velocity, and a velocity with a radial component needs their vector form \citep{Loktev2022}.
Exact geodesics, for example the closed-form trajectories of \citet{GrallaLupsasca2020}, or a numerical code (Chapters~9, 10 and~13) are needed inside the ISCO.
Emission from inside the ISCO also weakens the link between polarization and spin, because the inner edge of the emission no longer tracks the ISCO \citep{SchnittmanKrolik2009}.

\subsection{Comptonization}\label{ssec:compton}

Comptonization in a hot corona produces the hard power law and changes the polarization together with the spectrum.
Each scattering follows the Thomson law of Section~\ref{ssec:single} in the electron rest frame.
In the IXPE band the photon energy in that frame stays far below $m_ec^2$, and Klein--Nishina corrections enter only above $\sim50$~keV \citep{PS96}.
The relevant departure from Eq.~\eqref{eq:thomsonpol} at 2--8~keV is the thermal motion of the electrons, which for $\Theta=kT_{\rm e}/m_ec^2\gtrsim0.1$ reduces the polarization of each scattering order \citep{PV93,NP93}.
The electron temperature also sets the relation between scattering order and energy, since each scattering multiplies the photon energy on average by $A\simeq1+4\Theta+16\Theta^2$ \citep{RL79}.

Polarized Comptonization in slab coronae was first computed with the Rayleigh matrix \citep{ST85,HaardtMatt1993}, and a slab model based on the analytic solution of \citet{ST85} has been applied to a range of IXPE black-hole binaries and AGN \citep{Titarchuk2025}.
Later calculations replaced the Rayleigh matrix by the exact polarized Compton matrix for Maxwellian electrons in an iterative-scattering method \citep{NP93,PV93,PS96}, which is fast enough that the local Stokes vector of a slab can be tabulated in energy and angle once and reused in the integral of Section~\ref{sec:geometry}.
The code for the slab is public \citep{VeledinaPoutanen2022}.

\begin{figure}[t]
\centering
\includegraphics[width=\textwidth]{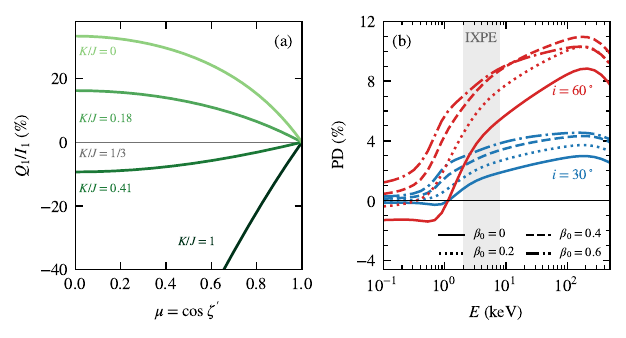}
\caption{Polarization from Comptonization in a slab. (a) Once-scattered
polarization $Q_1/I_1$ from Eq.~\eqref{eq:moments} against the escape cosine,
for seed fields axially symmetric about the slab normal: a beam along the
normal ($K=J$, which gives Eq.~\eqref{eq:thomsonpol}), the disk field of
Eq.~\eqref{eq:aes} ($K/J=0.41$), an isotropic field, the same disk field seen
from a layer moving along the normal at $\beta=0.4$ without attenuation
($K/J=0.18$), and a field in the plane ($K=0$). Positive values mean an
electric vector along the projected normal. (b) PD of a slab corona over a cold
disk, $kT_{\rm e}=100$~keV and $\tau_{\rm T}$ set by $\Gamma=1.6$, at
$i=30^\circ$ (blue) and $60^\circ$ (red), for outflow velocities
$\beta_0=0$, 0.2, 0.4 and 0.6. In the static slab the PD is negative below
about 1~keV, where first-order scattering dominates, and positive above it,
where higher orders dominate. For $\beta_0\gtrsim0.4$ the PD is positive at all
energies. The IXPE band is shaded. Panel (b) shows the curves of model A from
Fig.~3 of \citet{Poutanen2023}, digitized and replotted; that article is
published under the Creative Commons Attribution 4.0 licence (CC BY 4.0).}
\label{fig:compton}
\end{figure}

In a static slab lying above the disk that supplies its seed photons, first-order scattering of disk photons produces weak polarization parallel to the slab, while higher orders produce polarization perpendicular to it (Section~\ref{ssec:single};
Fig.~\ref{fig:compton}), with the PD of successive orders approaching an asymptotic value after a few scatterings \citep{PS96,Niedzwiecki2025}.
That asymptotic value depends on the optical depth, the electron temperature and the viewing angle \citep{PS96}.
Within one order the PD first decreases with energy, because the largest energy gains come from backward scatterings that add little polarization \citep{PS96}.
For $kT_{\rm e}\approx100$~keV ($A\approx2.4$) and a seed blackbody with $kT_{\rm bb}\approx0.1$~keV (mean photon energy $\approx0.3$~keV), 2~keV is reached on average after two scatterings and 8~keV after four.
At $\tau\sim1$ the weight of successive orders falls roughly geometrically, so the band is dominated by the second to fourth orders, close to the asymptotic PD.
A steep rise of the PD across the IXPE band therefore requires first-order photons to reach a few keV, which happens when the seed photons are hot, as at the inner edge of a soft-state disk \citep{Niedzwiecki2025}.
The dependence of the PD on the shape of the corona is discussed together with the geometric integration (Section~\ref{ssec:extended}).

The position angle acquires its own energy dependence once the emitter sits deep in the potential.
Emission from the innermost radii, which dominates at the highest energies, is rotated most strongly by the relativistic transport of Section~\ref{sec:transport} (shown for the thermal disk by \citealt{Loktev2024}).
For a corona whose emission follows the radial dissipation profile of a Novikov--Thorne disk, a high spin then rotates the PA across the band, while an extended or low-spin one does not.
This was first computed for several corona geometries by \citet{SchnittmanKrolik2010} and \citet{Beheshtipour2017}, and applied to Cygnus~X-1 by \citet{Niedzwiecki2025}.
The mixing of contributions whose PAs have been rotated by different amounts also lowers the net PD.
In the soft state of Cygnus~X-1 the PA is flat and aligned with the jet while the PD rises with energy.
In the coronal reading the absence of PA rotation favors low spin with an outflowing corona \citep{Niedzwiecki2025}, and \citet{KrawczynskiHu2025} propose an outflowing pair layer.
The alternative interpretation, returning radiation at high spin \citep{Steiner2024}, is discussed in Section~\ref{ssec:reflection}.

If the scattering plasma moves away from the disk at a mildly relativistic speed, the seed photons arrive in its rest frame from directions closer to the slab plane, and for $0.1\lesssim\beta\lesssim0.8$ single scattering of the unattenuated disk field polarizes along the slab normal \citep{Beloborodov98pol}.
With attenuation in the slab, first-order scattering can stay parallel to it \citep{Poutanen2023}.
Comptonization in such an outflow gives a PD of about $4\%$ at $i\lesssim30^\circ$ for terminal velocities $\beta_0\gtrsim0.4$ when the seed photons are internal to the flow, nearly independent of energy in the IXPE band; with seed photons from the underlying disk, which keep the rise of the PD with energy, $\beta_0\gtrsim0.6$ is needed at $i=30^\circ$ \citep{Poutanen2023}.
\citet{Niedzwiecki2025} need $\simeq0.3c$ for the soft state of Cygnus~X-1.
The outflow changes only step 1, the local model, because the Comptonization has to be recomputed in the frame of the moving plasma \citep{Poutanen2023}.
The boost from the outflow frame along the disk normal adds no PA rotation if the outflow speed is defined in the frame corotating with the disk (Section~\ref{ssec:artpol}), and the result is then integrated and transported like any other local model.

For the hard state of Cygnus~X-1, where the outflow was proposed, it is one of several readings of the $\approx4\%$ PD along the jet, compared in Section~\ref{ssec:degeneracy}.
Broader corona-geometry constraints from IXPE are developed in the accretion chapter (Chapter~5).

\subsection{Scattering off external matter: reflection and winds}
\label{ssec:reflection}

Reflection and wind scattering are both scattering of the central radiation off cold or optically thin matter elsewhere in the system, on the face of the disk or torus in the first case and in an extended outflow in the second.
A photon arriving from the central source and scattering once toward the observer comes out polarized perpendicular to the scattering plane, with a degree set by the scattering angle through Eq.~\eqref{eq:thomsonpol}
\citep{Matt1993}.

Reflection off optically thick cold matter is controlled by the single-scattering albedo $\lambda$, the probability that an interaction is a scattering rather than a photoabsorption.
A photon reflected after $n$ scatterings survived with probability $\lambda^n$, so where $\lambda\ll 1$ the little light that is reflected has mostly scattered once, and its PD stays close to the single-scattering value for the geometry, nearly independent of energy; this is the strong-absorption limit of the selection described in Section~\ref{ssec:chandra}.
For neutral matter this holds over most of the IXPE band, where $\lambda$ rises with energy but stays well below unity \citep{Veledina2024}, and drops again at the Fe~K edge.
Multiple scattering lowers the PD of the reflected component appreciably only where $\lambda$ approaches unity, at higher energies or in strongly ionized matter \citep{Matt1993,PNS96}.
The energy dependence of the observed PD then comes mostly from the mixture with the primary emission.
Photoabsorption cuts the reflected flux off at low energies, so a reflected component added to a less polarized primary that is also seen makes the total PD rise with energy \citep{Podgorny2026refl}.
If the primary is hidden, the observed PD is that of the reflection alone and stays flat, which is the case of Cygnus~X-3 (Section~\ref{ssec:orbital}).
The Green's matrix of \citet{PNS96} gives the reflected Stokes vector for arbitrary incidence and is the natural local model here.
The fluorescent Fe~K$\alpha$ line at $6.4$~keV is emitted unpolarized; the fraction of line photons scattered on their way out acquires a weak polarization parallel to the surface \citep[the internal-source problem of][]{Cha60}.
At IXPE resolution the line produces a shallow depression of the PD near 6--7~keV.

The same calculation applies to a disk wind, in which the scattering matter is an extended outflow.
A slow equatorial wind, of the kind routinely seen in absorption, intercepts and rescatters a fraction of the central flux, and the rescattered light is polarized even when the wind is spatially unresolved.
\citet{Nitindala2025} treat the wind as an axisymmetric, static scattering medium with a Gaussian latitude profile of optical depth, and compute single Thomson scattering of a central source with a prescribed angular pattern.
Axisymmetry forces $U=0$, so the PA is parallel or perpendicular to the axis and, since the scattering happens far from the hole, independent of energy, as long as the wind is fully ionized and the scattering is pure Thomson; a partially ionized wind brings back an energy-dependent albedo, with edges and lines.
The PD grows with inclination and with the opening angle, and reaches about $8\%$ at high inclination for parameters relevant to 4U~1630$-$47.
Orbital modulation requires a non-axisymmetric medium (Section~\ref{ssec:orbital}).
In the optically thin limit the mean interaction cosines have closed forms in terms of error functions \citep{Nitindala2025}.
Models of thermal-radiative winds with detailed structure find that wind scattering can instead lower the PD \citep{Tomaru2024}.
Chapter~12 treats analytic and numerical wind models.

Reflection also occurs within the disk itself, when photons from the inner annuli are bent back onto the disk \citep{Cunningham1976} and scattered toward the observer.
Many of these photons travel close to the disk surface and are scattered toward the observer through angles near $90^\circ$, which in single scattering gives a PD close to $100\%$ \citep{SchnittmanKrolik2009}.
The reflected component is therefore strongly polarized, to a degree set by the reflection law and the albedo, and its polarization lies along the projected disk axis, perpendicular to that of the direct emission \citep{AgolKrolik2000,SchnittmanKrolik2009}.
The returning photons travel nearly in the disk plane, radially outward, and those scattered toward the observer from the sides of the hole turn through about $90^\circ$, so their electric vector, perpendicular to both directions, lies along the projected axis.
Near the hole the disk is highly ionized and its albedo is close to unity, so multiple scattering lowers the reflected PD below the single-scattering value.
Its share of the flux rises steeply with spin, and for $a\gtrsim0.9$ and unit albedo it can dominate the polarized flux above the thermal peak and turn the PA by $90^\circ$ \citep{SchnittmanKrolik2009}; a realistic albedo profile weakens the effect \citep{Taverna2020}.
How much it contributes in real soft states is disputed.
Fits to 4U~1957+115 \citep{Marra2024} and to the soft state of Cygnus~X-1 \citep{Steiner2024} attribute the rising PD to returning radiation from a rapidly spinning hole, while a re-analysis of the Cygnus~X-1 data that models the returning photons together with Comptonization finds that they carry under $5\%$ of the flux \citep{Niedzwiecki2025}.
\citet{Niedzwiecki2025} trace the difference to the disk parameters of the earlier model, which overpredict the observed spectrum; with those parameters the returning share of the 3--4~keV PD rises from $\lesssim25\%$ to $\gtrsim50\%$.
Spin measurements are reviewed in Chapter~4. {What it would take to add returning radiation to the explicit transport is discussed in Section~\ref{ssec:artpol}.}
Reflection off the disk, including relativistically broadened disk reflection \citep{Dovciak2004pol} and returning radiation, is the subject of Chapter~8.

\subsection{Synchrotron radiation}
\label{ssec:synchrotron}

Synchrotron emission from relativistic electrons with a power-law distribution $N(\gamma)\propto\gamma^{-s}$ in a uniform field is polarized perpendicular to the projected comoving field, at most
\begin{equation}
\label{eq:synch}
p = \frac{s+1}{s+7/3},
\end{equation}
or $69$--$75\%$ for $s=2$--3 \citep{RL79}.
In X-rays the realized PD is lowered by disorder of the field along the line of sight; internal Faraday rotation, which scrambles the angle at mm wavelengths \citep{Burn66}, falls as the square of the wavelength and is small in X-ray synchrotron sources, unlike Faraday rotation in the cold disk atmosphere of Section~\ref{ssec:chandra}.
The X-ray-emitting electrons also cool fastest and fill smaller regions near the acceleration site, where the field can be more ordered, so in blazars the X-ray PD exceeds the optical one \citep{Liodakis2022}.
The X-ray synchrotron sources, jets, pulsar-wind nebulae, supernova remnants and the lobes of SS~433, are treated in Chapter~6, and the same calculation describes the mm-wave images of M87* and Sgr~A* (Chapter~13).

\begin{figure}[t]
\centering
\includegraphics[width=0.85\textwidth]{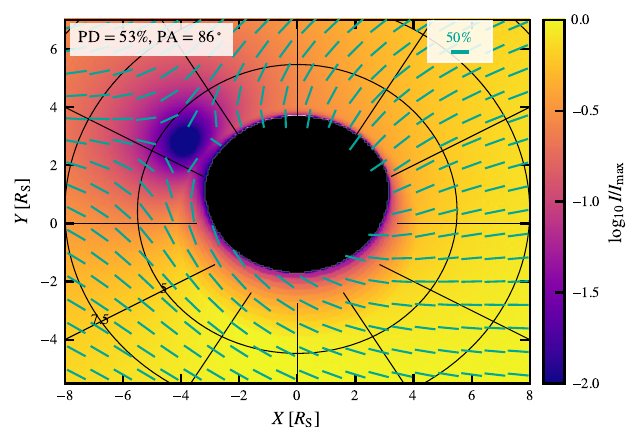}
\caption{Synchrotron image of a geometrically thick, optically thin disk around
a Schwarzschild black hole, computed with the explicit transport of
Section~\ref{ssec:artpol} for the configuration of Fig.~15 of
\citet{Veledina2025}: $i=30^\circ$, vertical magnetic field, power-law electrons
with $P_{\rm s}=75\%$, Keplerian rotation, and a half-thickness of $30^\circ$ at
the ISCO ($h=1.73\,R_{\rm S}$) represented by eleven layers. The emissivity is
constant out to $12\,R_{\rm S}$. Color: intensity. Sticks: PD (length) and PA
of the emission summed over each cell. Thin lines: mid-plane radii of 5, 7.5 and
$10\,R_{\rm S}$ and azimuths every $30^\circ$. Near $(-3.5,3)\,R_{\rm S}$ the photons leave along the comoving field, so the intensity vanishes and the PA turns through all angles around that point, which cancels the PD summed over a cell. The net PD is $53\%$, with the
PA at $86^\circ$ from the projected axis.}
\label{fig:synchdisk}
\end{figure}

Once a field geometry is assumed, the synchrotron Stokes vector goes through the same geometric integration and relativistic transport as any scattering mechanism, but it does not have the form of Eq.~\eqref{eq:localstokes}.
The emissivity depends on the angle between $\uvec{k}'$ and $\vec{B}'$ in the comoving frame, $\propto\sin^{(s+1)/2}$ of that angle for a power law, and the PA is perpendicular to the projection of $\vec{B}'$, which requires transforming the field into the comoving frame.
The emission is volumetric and optically thin.
\citet{Narayan2021} computed polarized synchrotron images of a ring around a Schwarzschild hole (Section~\ref{ssec:alternatives}).
\citet{Veledina2025} adapted {\artpol\ }to synchrotron emission for a non-spinning hole, derived the local-to-observer conversion of intensity, PD, and PA for matter that is allowed to sit above the equatorial plane and to move non-circularly, and applied it to polarimetric images and hot spots around accreting black holes.
The transport formulae of Section~\ref{ssec:artpol} were extended for this, and they apply once the local vector is computed.
In Fig.~\ref{fig:synchdisk} we recompute one of their configurations: a thick disk threaded by a vertical field, with the explicit transport.
Each of eleven layers has its own elevation, so the PA of an element depends on azimuth and on height, and the summed PD falls from the maximum $P_{\rm s}=75\%$ of Eq.~\eqref{eq:synch} to $53\%$.

\section{Geometric integration: from a local element to an extended source}
\label{sec:geometry}

Step 2 is the integration of the local Stokes vector over the source.
Polarimetry constrains the geometry through this step, because a flux is a scalar sum that loses orientation, whereas Stokes $Q$ and $U$ are added as oriented quantities and their integral retains information about how the source is arranged on the sky.
The relativistic factors appear in the integrals below and are given in Section~\ref{sec:transport}.

\subsection{Frames, bases and position-angle conventions}
\label{ssec:frames}

We use two frames at the emission point and a third at the observer.
The radiation is generated in the comoving frame of the emitting matter, where the local model of Section~\ref{sec:local} applies and where the photon direction $\uvec{k}'_0$, the emission angle $\zeta'$ and the local PA $\chi_0$ are defined.
The photon direction $\uvec{k}_0$ and the angles of Section~\ref{ssec:artpol} are defined in the static frame at the emission point (the locally non-rotating frame for a Kerr hole), from which a Lorentz boost leads to the comoving frame.
The Stokes parameters from every element are then summed in the observer frame.
Each frame carries its own polarization basis.
In the comoving frame it is
\begin{equation}
\label{eq:combasis}
\uvec{e}'_1 = \frac{\uvec{n}-\cos\zeta'\,\uvec{k}'_0}{\sin\zeta'},
\qquad
\uvec{e}'_2 = \frac{\uvec{k}'_0\times\uvec{n}}{\sin\zeta'},
\end{equation}
with $\uvec{n}$ the local normal, and $\chi_0$ is measured from $\uvec{e}'_1$; the Chandrasekhar case $\chi_0=\pi/2$ is an electric vector along $\uvec{e}'_2$, perpendicular to the meridional plane.
At the observer we use, as \artpol\ does, the basis fixed by the projected disk axis and the observer,
\begin{equation}
\label{eq:obsbasis}
\uvec{e}_1 = \frac{\uvec{n}-\cos i\,\uvec{o}}{\sin i},
\qquad
\uvec{e}_2 = \frac{\uvec{o}\times\uvec{n}}{\sin i},
\end{equation}
with $\uvec{n}$ the disk normal and $\uvec{o}$ the direction to the observer at inclination $i$.
A change of basis only rotates $(Q,U)$, by twice the angle between the old and new reference directions.
A change of frame also changes $I$, through the Doppler and redshift factors.
The special-relativistic rotation $\chi^{\rm SR}$ of Section~\ref{ssec:artpol} is the rotation between the comoving basis and the static-frame basis at emission, and the general-relativistic rotation $\chi^{\rm GR}$ is the rotation from the static-frame basis at emission to the observer basis.

Here and in Section~\ref{sec:transport} we use the following coordinates.
The disk normal is $\uvec{n}=(0,0,1)$, the observer lies in the $x$--$z$ plane at $\uvec{o}=(\sin i,0,\cos i)$ with $i<90^\circ$, a surface element sits along $\uvec{r}=(\cos\varphi,\sin\varphi,0)$ at azimuth $\varphi$, and the disk rotates counterclockwise about $\uvec{n}$, with velocity along $\uvec{v}=(-\sin\varphi,\cos\varphi,0)$.
With these definitions $(\uvec{e}_1,\uvec{e}_2,\uvec{o})$ is right-handed, so $\chi$ is measured counterclockwise on the sky from the projected disk axis, as in the IAU convention.
The local Chandrasekhar polarization, $\chi_0=\pi/2$, gives $Q<0$ in this basis, polarization perpendicular to the projected axis.
Reversing the sense of rotation flips $\chi^{\rm SR}$ at each element and is equivalent to the reflection $\varphi\to-\varphi$ of the disk, so it reverses the sign of the integrated $F_U$ and of any PA rotation away from the projected axis.
The sense of rotation on the sky is usually unknown, so the direction of any energy-dependent PA rotation carries a two-fold ambiguity.
A rotation of the basis by $90^\circ$ ($\uvec{e}_1\to\uvec{e}_2$, $\uvec{e}_2\to-\uvec{e}_1$) and the $180^\circ$ director ambiguity are conventions.
The physical quantities are the PA relative to the projected axis and the sign of $Q$, which says whether the net polarization is parallel or perpendicular to it.
Measured PAs are quoted east of north, so a model PA $\chi$ appears on the sky at $\Omega+\chi$, where $\Omega$ is the position angle of the projected disk axis, known when a jet marks it and otherwise a free parameter of the fit.

The relativistic part of the PA enters the integral through the Mueller matrix
\begin{equation}
\label{eq:Mrot}
\mathbf{M}(\chi^{\rm tot}) = \begin{bmatrix} 1 & 0 & 0 \\
0 & \cos 2\chi^{\rm tot} & -\sin 2\chi^{\rm tot} \\
0 & \sin 2\chi^{\rm tot} & \cos 2\chi^{\rm tot} \end{bmatrix},
\qquad \chi^{\rm tot}=\chi^{\rm GR}+\chi^{\rm SR}.
\end{equation}
The PA of the contribution from one element on the sky is $\chi_0+\chi^{\rm GR}+\chi^{\rm SR}$; $\chi_0$ is carried by the local vector $\vec{I}'_{E'}$ and $\chi^{\rm tot}$ by $\mathbf{M}$.

\subsection{The flat equatorial disk}
\label{ssec:flatdisk}

Consider a flat disk at inclination $i$ whose annuli radiate the Chandrasekhar local model of Section~\ref{ssec:chandra}.
With the relativistic factors included, the observed Stokes flux is
\begin{equation}
\label{eq:diskint}
\begin{bmatrix} F_I \\ F_Q \\ F_U \end{bmatrix}(E)
= \frac{\rs^2}{d^2}\int_{\risco}^{r_{\rm out}}\!\! \frac{r\,\rmd r}{\sqrt{\mathcal{D}}}
\int_0^{2\pi}\!\rmd\varphi\;
g^3\,\mathcal{L}\,\cos\zeta\;
\mathbf{M}\!\left(\chi^{\rm tot}(r,\varphi)\right)\vec{I}'_{E'}(\zeta'),
\end{equation}
with $d$ the distance, $E'=E/g$, and $\mathbf{M}$ the rotation matrix \eqref{eq:Mrot}.
The factor $1/\sqrt{\mathcal{D}}$, with $\mathcal{D}=1-1/r+a^2/4r^2$, turns the coordinate radius into proper radial length (Section~\ref{ssec:artpol} discusses this choice in Kerr); for $a=0$ it raises the weight of the inner disk by $22\%$ at $r=3$, the ISCO, and it reaches $41\%$ at $r=2$.
The redshift $g$ and the lensing factor $\mathcal{L}$ are given in Section~\ref{sec:transport}; the factor $g^3$ follows from the invariance of $I_E/E^3$ along the ray.
In flat space $\mathcal{L}=\mathcal{D}=1$ and $g=\delta$.

In the Newtonian limit, with a static disk and straight rays, every element is seen along the same direction $\uvec{o}$, so all elements share the meridional plane spanned by $\uvec{n}$ and $\uvec{o}$ and the emission angle
\begin{equation}
\cos\zeta = \cos i .
\end{equation}
The rotations of Section~\ref{sec:transport} vanish, $\mathbf{M}$ is the identity, and Eq.~\eqref{eq:diskint} gives $F_U=0$ and $F_Q/F_I=-p_{\rm es}(i)$ whatever the radial emissivity.
The disk is polarized like a single patch of Chandrasekhar atmosphere seen at angle $i$, with the electric vector in the disk plane, perpendicular to the projected axis \citep{Rees1975,Cha60}.
Equation~\eqref{eq:pes} gives about $0.4\%$ at $i=30^\circ$, $2.1\%$ at $60^\circ$, $4.5\%$ at $75^\circ$ and $8\%$ at $85^\circ$.
The zero for a face-on disk comes from $p_{\rm es}(0)=0$.

Azimuthal structure appears once the matter moves or the rays bend.
Aberration by the orbital motion makes the PA depend on $\varphi$ already in flat space \citep{Pineault1977pol_schw}, light bending adds a further $\varphi$-dependent rotation, and the partial cancellation of the rotated contributions lowers the PD and turns the PA (Section~\ref{sec:transport}).
Figure~4 of \citet{Loktev2024} shows the local polarization over the image of a Kerr disk, from the explicit transport and from exact ray tracing.

\subsection{Extended and non-planar geometries}
\label{ssec:extended}

For a source other than a flat disk only the integration domain and the local viewing angle change.

\begin{figure}[t]
\centering
\includegraphics[width=0.85\textwidth]{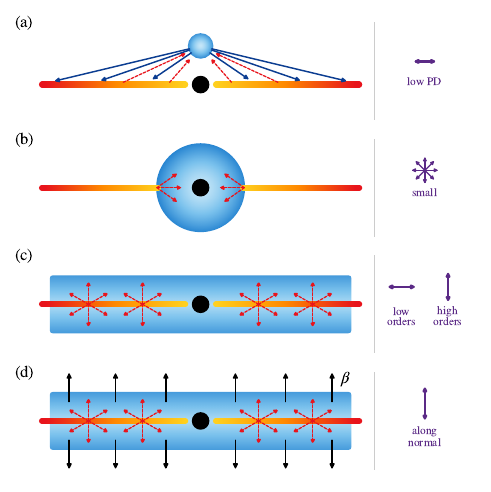}
\caption{The corona geometries discussed in Section~\ref{ssec:extended}.
(a) Lamppost: a compact cloud on the axis Comptonizes seed photons from the disk
below (red dashed) and illuminates the disk (blue). The photons scattered
first come from a field peaked along the axis ($K>J/3$ in Fig.~\ref{fig:compton}a), so the escaping
light is polarized parallel to the disk, as is the light reflected off the disk;
the PD stays at a few per cent at most. (b) A near-spherical corona inside a
truncated disk gives a low PD after integration. (c) A static slab keeps a preferred plane.
Its PD reaches $\approx25\%$ near edge-on for $\tau_{\rm T}\approx0.5$, parallel to
the slab for low scattering orders and along the normal for higher ones. (d) A
mildly relativistic outflow (black arrows) aberrates the seed photons and
polarizes the scattered light along the slab normal
(Section~\ref{ssec:compton}). It also raises the PD, so that its relative
change across the IXPE band is different than for a static slab
(Fig.~\ref{fig:compton}b). Purple double arrows give the orientation of the
escaping polarization for an observer in the plane of the figure. Panels
(b)--(d) are drawn after Fig.~1 of \citet{Poutanen2023}.}
\label{fig:corona}
\end{figure}

For the Comptonization of Section~\ref{ssec:compton} the source is a corona above the disk.
A slab and a sphere share the local scattering law and differ only in the integration domain (Fig.~\ref{fig:corona}).
A spherical corona is nearly symmetric about any line of sight, so the oriented $Q$ and $U$ contributions largely cancel; hemispherical and cylindrical coronae give lower PD than a slab \citep{PS96}, and reflection from the disk keeps the PD finite even when the corona itself is nearly spherical \citep{Matt1993,PNS96}.
A slab keeps a preferred plane.
For a Thomson-thick slab the emergent polarization approaches the Chandrasekhar law, parallel to the slab and at most $11.7\%$.
Thinner slabs are polarized along the slab normal.
For a static slab the Comptonized PD reaches about $25\%$ near edge-on ($\cos i=0.11$) for $\tau_{\rm T}=0.5$ and about $5\%$ for $\tau_{\rm T}=0.05$ ($\Theta=0.11$, $T_{\rm bb}=10$~eV;
\citealt{PS96}).
Rayleigh-matrix calculations give about twice the first value and several times the second ($45\%$ and $33\%$ in \citealt{HaardtMatt1993}).
The error of the Rayleigh matrix grows as the optical depth falls and the temperature rises.
In the convention of \citet{PS96} positive $Q$ means an electric vector along the slab normal.
At fixed optical depth a second sign change occurs with energy, between low scattering orders (parallel to the slab) and higher orders (along the normal), as described in Section~\ref{ssec:compton}.
An outflow with $\beta_0\gtrsim0.4$ removes the parallel part.
In the hard state of Cygnus~X-1 the PA lies along the radio jet, which \citet{Krawczynski22} read as a corona extended in the plane of the disk (other readings in Section~\ref{ssec:degeneracy}).
The difference between a lamppost and an extended corona then enters only through the integration domain.
The lamppost is used mainly in spectral models of relativistic reflection \citep{Dauser2013} and in timing models of X-ray reverberation \citep{Uttley2014}.
For polarization a point source on the axis is too crude, and a vertically extended corona has to be described by a physically motivated geometry, such as the relativistic outflow along the jet of \citet{DexterBegelman2024}.

The same reasoning applies to Seyfert galaxies (results in Chapter~5, Monte Carlo coronal models in Chapter~9).
In NGC~4151 and IC~4329A the PA is close to the radio axis, and slab-like or outflowing coronae are favored over a spherical lamppost \citep{Gianolli2023,Ingram2023};
MCG-5-23-16 gives an upper limit \citep{Marinucci2022,Tagliacozzo2023}.

\begin{figure}[t]
\centering
\includegraphics[width=\textwidth]{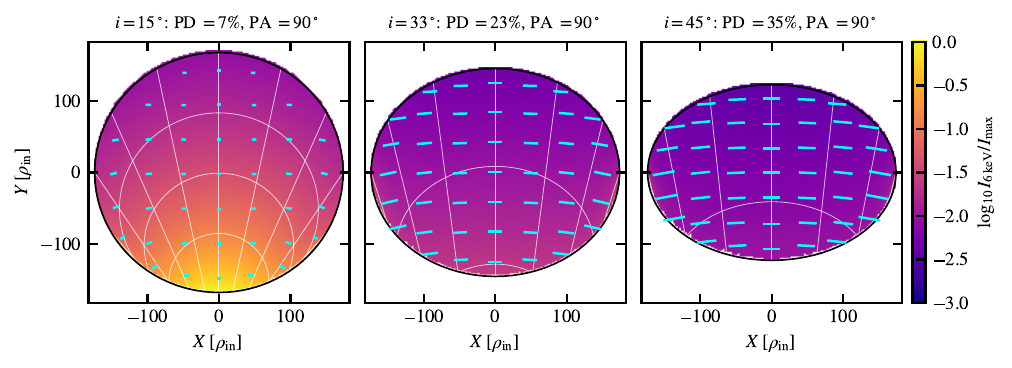}
\caption{Light from a central point source reflected once by the walls of a
conical funnel (grazing angle $10^\circ$, wall length $10^3$ base radii, walls
flowing outward at $0.2c$), seen at (a) $15^\circ$, (b) $33^\circ$ and (c)
$45^\circ$ from the funnel axis. The walls reflect as a semi-infinite
electron-scattering atmosphere \citep{Cha60}, and the polarization is carried
from the comoving frame of the wall to the observer by the Lorentz rotation of
the basis of \citet{Loktev2022}. Color: intensity at 6~keV. Sticks: PD and PA
binned on the sky. Black: the rim of the funnel. White: circles of constant
height and generatrices on the visible wall. Only light leaving through the
opening is shown. After the funnel model of \citet{Ahlberg2026}, single
reflection only.}
\label{fig:funnel}
\end{figure}

Reflection off the walls of a super-Eddington funnel is a geometry in which the analytic route is exact for single reflection.
The local law is the reflection matrix of a conservative electron-scattering atmosphere \citep{Cha60} and the walls are a cone.
Without gravity, the transport reduces to the Lorentz rotation of the polarization basis between the outflowing wall and the observer \citep{Loktev2022}.
Figure~\ref{fig:funnel} shows single reflection for three viewing angles.
The PA is perpendicular to the projected funnel axis, and the PD grows from $7\%$ at $15^\circ$ to $35\%$ at $45^\circ$.
For a power-law source neither depends on energy, because a power law has no preferred energy, so the different Doppler shifts of the moving walls rescale it in the same way at every energy.
The walls here reflect as a fully ionized, conservative atmosphere; cold walls with a low albedo would reflect mostly by single scattering and give a higher PD (Section~\ref{ssec:reflection}).
\citet{Ahlberg2026} follow the multiple reflections by Monte Carlo.

Accretion columns on magnetized neutron stars are another domain for the same integral; their geometry is treated in the accreting-pulsar chapter (Chapter~11).
If the inner disk is tilted relative to the outer disk, the inner annuli, which dominate at high energy, present a different projected axis than the outer ones, and the integrated PA rotates with energy, an effect without a flat-disk analogue \citep{AbarrKrawczynski2020}.
A precessing inner flow modulates the PA with the precession phase \citep{Ingram15}.
An observed PA that swings with energy is therefore a candidate signature of a misaligned inner disk.
It can also be produced by the relativistic rotation of emission from small radii (Section~\ref{ssec:compton}) and, in neutron-star binaries, by the sum of two components with different PAs \citep{Farinelli2023,Bobrikova2025}.
With the vector form of the rotation angles \citep{Loktev2022}, each annulus can carry its own normal, so a warp with a prescribed tilt profile is within reach of the explicit transport \citep{Loktev2024}.
Warps whose structure has to be solved together with the radiation, and configurations in which the disk shadows itself, are beyond this approach, for now.

\subsection{Orbital modulation from scattering}
\label{ssec:orbital}

Scattering in a binary adds a time dependence that has a classical analytic description.
For single Thomson scattering in an optically thin medium corotating with the binary, the normalized Stokes parameters $q=Q/I$ and $u=U/I$ contain only the first and second harmonics of the orbital phase, with amplitudes fixed by the inclination and by a few moments of the scatterer distribution.
The second-harmonic terms trace an ellipse in the $(q,u)$ plane twice per orbit, with axis ratio $2\cos i/(1+\cos^2 i)$, so the inclination follows from its shape whatever the scatterer distribution \citep{BME78}; the first harmonic, traced once per orbit, carries the up-down asymmetry of the scatterers.
A medium symmetric about the orbital plane gives only the second harmonic, two maxima per orbit.
A dominant first harmonic needs matter concentrated above or below the plane; for a point scatterer at polar angle $\theta_0$ the first-harmonic amplitude scales as $\sin2\theta_0$ and the second as $\sin^2\theta_0$ \citep{Ahlberg2025}.

This description has been used most for Cygnus~X-3.
IXPE measured a PD of about $20\%$ in the hard state and about $10\%$ in the intermediate and ultrasoft states, with the PA perpendicular to the direction of the radio ejections \citep{Veledina2024,Veledina2024b}.
The hard-state PD is above the $11.7\%$ limit of a scattering disk and above what a corona gives at the inclination of the system.
Absorption in a partially ionized atmosphere can raise the PD above that limit (Section~\ref{ssec:chandra}), but the rise follows the albedo, which varies across the band, while a fully ionized atmosphere gives a PD that is independent of energy but conservative in value \citep{Taverna2021,Marra2025}.
Together with its independence of energy, this requires a reflection-dominated spectrum, in which the direct source is hidden and seen only after scattering in the surrounding medium, since comparable primary and reflected contributions would make the PD depend strongly on energy \citep{Veledina2024}.
\citet{Veledina2024} interpret this configuration as a Galactic ultraluminous source viewed through its funnel (Fig.~\ref{fig:funnel}).
The PA varies around the orbit nearly sinusoidally, with an amplitude of about $\pm5^\circ$ \citep{Veledina2024}, and the single-peaked profile points to a dominant first harmonic.
\citet{Ahlberg2025} build the polarized single-scattering integral over a parabolic-cylinder bow shock with an opaque scattering surface.
A shock symmetric about its centerline gives two maxima of $q$ per orbit; the single-peaked profile is recovered only when the shock is asymmetric across the centerline, with a near-constant component $q_0=-24.1\%\pm0.4\%$.
The shock has to hide its scattering surface over part of the orbit, so it must be at least moderately optically thick.

In the hard state of Cygnus~X-1 the same harmonic form was used to test for orbital variability.
The PA changes around the orbit with an amplitude of $\lesssim10^\circ$, which \citet{Kravtsov2025} attribute to scattering in the intrabinary structure; with the harmonic fit the variations are marginally significant.

\subsection{Degeneracies left by the integration}
\label{ssec:degeneracy}

Different combinations of parameters can reproduce the same observables.
In the hard state of Cygnus~X-1 the 2--8~keV PD of $\approx4\%$ with the PA along the jet is reproduced by an inner flow inclined $15$--$30^\circ$ more than the orbit \citep{Krawczynski22}, by a slab corona outflowing at $\beta_0\approx0.4$ \citep{Poutanen2023}, by bulk Comptonization in a relativistic sheath \citep{DexterBegelman2024}, and by a static corona whose PD is raised by scattering in a disk wind \citep{Nitindala2025}.
\citet{KrawczynskiHu2025} exclude an extended electron-ion corona outflowing at $\sim c/2$ on energetic grounds and propose a pair layer, and \citet{Kravtsov2025} regard the velocities needed with disk seed photons as unrealistic.
The energy dependence across 2--8~keV differs: flat for the outflow with internal seed photons, rising once first-order scattering of disk photons reaches the band, and independent of energy for the wind-scattered part.
The configurations also differ in the response to precession of the inner flow, which predicts slow PA swings, and in the orbital modulation expected from an extended scatterer.
In the soft state of 4U~1957+115 the rise of the PD with energy is reproduced either by returning radiation with a high albedo or by a polarized Comptonized component \citep{Marra2024}.

\section{Relativistic transport}
\label{sec:transport}

Step 3 is the transport of the Stokes vector from each surface element to the observer through the curved spacetime.
Along the way the photon energy changes because of the Doppler effect and the gravitational redshift, and the solid angle that an element subtends at the observer changes because of gravitational lensing.
The trajectory bends, so the emission angle $\zeta$ that enters the local model differs from the angle a straight line would give.
Finally, the plane of polarization rotates along the path.
The first three effects enter spectral models as well, and only the rotation is specific to polarimetry.
In the disk integral \eqref{eq:diskint} they appear as the redshift factor $g$, the lensing factor $\mathcal{L}$ and the rotation matrix $\mathbf{M}$.

\subsection{The propagation problem}
\label{ssec:propagation}

In Boyer--Lindquist coordinates each null geodesic of the Kerr metric conserves the energy, the axial angular momentum and the Carter constant, so photon orbits are integrable and can be reduced to elliptic integrals \citep{Dexter2009,ynogkm,AART}.
Frame dragging has no Newtonian analogue and adds its own rotation of the polarization plane along non-planar Kerr trajectories \citep{ConnorsPiranStark1980}; for a ray passing the hole the spin-induced part is proportional to the line-of-sight component of its angular momentum \citep{Ishihara1988}.
For a thin disk most of the spin dependence of the PA comes through the ISCO, because spin moves the inner edge into the region where bending and aberration rotate the PA most and where the emission angle departs most from the inclination \citep{Dovciak2008,SchnittmanKrolik2009}.
The Schwarzschild-path approximation of Section~\ref{ssec:artpol} omits the frame-dragging part, so its accuracy bounds the size of this part.
Where the flux is within a factor of ten of its peak, the whole difference from Kerr ray tracing is at most $6^\circ$ in PA for $a=0.8$--$0.94$ at $i=80^\circ$ and $1^\circ$ for $a\le0.5$.

We assume that the radiation is transported through vacuum, which is also why we can drop $V$.
The medium fixes the local Stokes vector, and the radiation then propagates through empty curved spacetime, along which the polarization degree, including any circular part, is conserved.
In a magnetized plasma Faraday rotation turns the linear plane and Faraday conversion generates $V$ \citep{Broderick2004}.
Along the path from the disk surface to the observer both are negligible in X-rays, rotation scaling as $\lambda^2$ and conversion more steeply still.
Inside the emitting region they need not be negligible (Section~\ref{ssec:chandra};
\citealt{Krawczynski2026}).

For a given ray the polarization rotation can be obtained by tracing the geodesic or from an explicit approximation (tabulating the result once is a third option, Section~\ref{ssec:alternatives}).
Along a Kerr null geodesic the Walker--Penrose constant \citep{WalkerPenrose1970} is conserved, and it gives the rotation of the polarization plane in closed form once the photon's constants of motion are known \citep{ConnorsStark1977,ConnorsPiranStark1980,Dovciak2008}.
The expensive part is finding, for each disk element, the geodesic that reaches the observer.
Codes such as those of Chapters~9 and~10 do this numerically, and the result is exact up to numerical resolution, at the cost of integrating a geodesic for every emission point and converging the result to the scale of the observational error.
In \artpol\ this map is replaced by an explicit approximation.
If the bending is written in closed form, the rotation angle becomes an explicit function of $(r,\varphi,i)$, with the spin entering through the orbital velocity, and the transport step reduces to a single algebraic evaluation.

\subsection{Explicit position-angle rotation: the \artpol\ formulae}
\label{ssec:artpol}

An explicit formula is possible because photon trajectories in the Schwarzschild metric are planar.
Each geodesic stays in the plane containing the emission point, the observer, and the center, so parallel transport of the polarization vector reduces to conservation of its angle to the fixed normal of that plane, and the rotation of the basis is a sum of ordinary three-dimensional rotations \citep{Pineault1977pol_schw,Loktev2022}.
We work in the frame fixed in Section~\ref{ssec:frames}.
For an unpolarized Schwarzschild disk the geometry and kinematics below were given by \citet[Sect.~4.2]{Poutanen2020bending}, following \citet{PoutanenGierlinski2003} and \citet{PoutanenBeloborodov2006}, and \citet{Loktev2022} added the rotation angles.
We use $\uvec{n}=(0,0,1)$, $\uvec{o}=(\sin i,0,\cos i)$, $\uvec{r}=(\cos\varphi,\sin\varphi,0)$ and $\uvec{v}=(-\sin\varphi,\cos\varphi,0)$ (the geometry is drawn in Fig.~1 of \citealt{Loktev2024}).
The angle between the element and the observer is
\begin{equation}
\label{eq:cospsi}
\cos\psi = \uvec{r}\cdot\uvec{o} = \sin i\,\cos\varphi,
\end{equation}
and the photon escapes along
\begin{equation}
\label{eq:k0}
\uvec{k}_0 = \frac{\sin\alpha\,\uvec{o}+\sin(\psi-\alpha)\,\uvec{r}}{\sin\psi},
\end{equation}
where $\alpha$ is the angle between the emitted photon and the radius vector, $\cos\alpha=\uvec{r}\cdot\uvec{k}_0$, tied to $\psi$ by the bending relation below.
The emission angle in the static frame is
\begin{equation}
\label{eq:coszeta}
\cos\zeta = \uvec{n}\cdot\uvec{k}_0 = \frac{\sin\alpha}{\sin\psi}\cos i .
\end{equation}

The matter moves on Keplerian orbits with speed $\beta$ relative to the locally non-rotating observer \citep{1972ApJ...178..347B,Poutanen2020bending,Loktev2024},\footnote{\label{fn:beta}Eq.~(4) of \citet{Loktev2024} has a misprint in the last term of $\mathcal{F}$, which reads $a^2/4r^3$ and should be $a^2/4r^2$.
With $\tilde r=R/r_{\rm g}=2r$, the velocity is $\beta=\mathcal{A}_{\rm K}(\Omega_{\rm K}-\omega)/(\tilde r^2\sqrt{\Delta})$, with $\Omega_{\rm K}=1/(\tilde r^{3/2}+a)$, $\omega=2a\tilde r/\mathcal{A}_{\rm K}$, $\Delta=\tilde r^2-2\tilde r+a^2$ and $\mathcal{A}_{\rm K}=(\tilde r^2+a^2)^2-a^2\Delta$.
The misprint is in the paper only; the calculations used the correct velocity.}
and $\gamma=(1-\beta^2)^{-1/2}$.
The direction cosine of the photon relative to the velocity, the Doppler factor and its comoving counterpart are
\begin{equation}
\label{eq:doppler}
\cos\xi=\uvec{v}\cdot\uvec{k}_0=-\frac{\sin\alpha}{\sin\psi}\sin i\,\sin\varphi,\qquad
\delta=\frac{1}{\gamma(1-\beta\cos\xi)},\qquad
\cos\xi'=\frac{\cos\xi-\beta}{1-\beta\cos\xi},
\end{equation}
and the comoving emission angle that enters the local model is $\cos\zeta'=\delta\cos\zeta$.

The light bending is taken from the approximation of \citet{Poutanen2020bending},
\begin{equation}
\label{eq:bending}
\cos\alpha = 1-(1-u)y\left\{1+\frac{u^2y^2}{112}
-\frac{{\rm e}}{100}uy\left[\ln\!\left(1-\frac{y}{2}\right)+\frac{y}{2}\right]\right\},
\end{equation}
with $y=1-\cos\psi$ and $u=1/r=\rs/R$ as in \citet{Poutanen2020bending}.
The same approximation gives the lensing factor $\mathcal{L}=(1-u)^{-1}\,\rmd\cos\alpha/\rmd\cos\psi$ in closed form,
\begin{equation}
\label{eq:lensing}
\mathcal{L} = 1+\frac{3u^2y^2}{112}-\frac{{\rm e}}{100}uy
\left[2\ln\!\left(1-\frac{y}{2}\right)+y\,\frac{1-3y/4}{1-y/2}\right].
\end{equation}
Beloborodov's linear relation, $1-\cos\alpha=(1-u)(1-\cos\psi)$ \citep{B02}, is accurate to $1\%$ at $r=3$ for $\alpha<75^\circ$ ($3\%$ at $\alpha=90^\circ$), but it implies $\mathcal{L}=1$ and misses the magnification of the far side of the inner disk at large $\psi$ by more than $10\%$.
Equation~\eqref{eq:bending} reproduces the bending angle to better than $0.2\%$ and the lensing factor to $3\%$ for emission outside the Schwarzschild photon orbit, $r>1.5$ ($3r_{\rm g}$), and trajectories that turn by less than about $160^\circ$ \citep{Poutanen2020bending}.
For a flat disk $\psi\le90^\circ+i$, so for $i>70^\circ$ part of the far side of the inner disk lies outside this domain.
There the bending angle is still good to about $1\%$, but $\mathcal{L}$ is overestimated, by about $25\%$ at $r=3$ and $45\%$ at $r=2$ for $\psi=170^\circ$.
Inside $r=1.5$ the formula is reliable only for near-radial emission, and inside $r=1$ it is undefined.
The ISCO \citep{1972ApJ...178..347B} drops below $r=1.5$ at $a\approx0.78$ and below $r=1$ ($2r_{\rm g}$) at $a=2\sqrt2/3\approx0.943$.
This spin is the formal upper limit of \artpol, and for $0.78\lesssim a<0.943$ the accuracy of the method is known only from the comparison with exact ray tracing described below.
Some high-spin values inferred in some studies of soft-state IXPE data lie above this limit \citep{Steiner2024,Marra2024,Zhao2025}, and the \artpol\ run reported by \citet{Steiner2024} for Cygnus~X-1 was made at $a=0.94$.
At such spins a thin Keplerian disk reaching down to the ISCO is a stronger assumption than the bending approximation, for this method and for exact ray tracing alike.

The total rotation of the PA is the sum of a special-relativistic piece from the boost at the emission point and a general-relativistic piece from the transport,
\begin{equation}
\label{eq:chisplit}
\chi^{\rm tot} = \chi^{\rm GR}+\chi^{\rm SR}.
\end{equation}
Because the trajectories are planar, both parts have simple explicit forms \citep{Loktev2022}:
\begin{equation}
\label{eq:chiGR}
\tan\chi^{\rm GR} = \frac{\cos i\,\sin\varphi}{\cos\varphi+\tilde a\,\sin i},
\qquad
\tilde a = \frac{1-\cos\alpha\,\cos\psi}{\cos\alpha-\cos\psi},
\end{equation}
\begin{equation}
\label{eq:chiSR}
\tan\chi^{\rm SR} = -\beta\,\frac{\cos\alpha\,\cos\zeta}{\sin^2\zeta-\beta\cos\xi}.
\end{equation}
Equation~\eqref{eq:chiGR} follows from the planarity of the path.
The trajectory lies in the plane with normal $\uvec{w}=\uvec{r}\times\uvec{o}/\sin\psi$, which is the same at every point of the path.
Parallel transport along a planar geodesic keeps the components of the polarization vector along $\uvec{w}$ and along $\uvec{w}\times\uvec{k}$ constant, so the angle between the polarization vector and $\uvec{w}$, measured about the photon direction, is conserved from the emission point to the observer.
The reference direction of the basis, the projection of the disk normal on the plane transverse to the photon, $\uvec{e}_1(\uvec{k})\propto\uvec{n}-(\uvec{n}\cdot\uvec{k})\uvec{k}$, does change along the path. $\chi^{\rm GR}$ is the difference between the angle from $\uvec{e}_1(\uvec{o})$ to $\uvec{w}$ about $\uvec{o}$ and the angle from $\uvec{e}_1(\uvec{k}_0)$ to $\uvec{w}$ about $\uvec{k}_0$, both measured counterclockwise about the photon direction; writing both with Eqs.~\eqref{eq:cospsi}--\eqref{eq:coszeta} gives Eq.~\eqref{eq:chiGR}.
For straight rays, $\alpha=\psi$, the two angles coincide: $\tilde a\to\infty$ and $\chi^{\rm GR}\to0$.
Equation~\eqref{eq:chiSR} follows from the Lorentz transformation of the comoving electric and magnetic fields of the wave into the static frame; $\chi^{\rm SR}$ is the change in the angle between the electric vector and the reference direction, $\uvec{e}'_1$ before the boost and $\uvec{e}_1(\uvec{k}_0)$ after it, and it vanishes for $\beta=0$.
The boost acts at the emission point and the transport afterwards, so the two rotations add.
The vector forms of both angles \citep{Loktev2022} are needed whenever the velocity is not azimuthal or the emitter is off the equatorial plane.
For an outflow along the disk normal, as in the outflowing corona of Section~\ref{ssec:compton}, with the outflow speed defined in the frame corotating with the disk, the boost from the plasma frame to the corotating frame adds no PA rotation, and Eqs.~\eqref{eq:chiGR}--\eqref{eq:chiSR} then apply with the orbital $\beta$.

The redshift factor for a disk in the equatorial plane takes the compact form
\begin{equation}
\label{eq:redshift}
g = \delta\left(\mathcal{X}+\mathcal{Y}\cos\xi\right),
\end{equation}
where $\mathcal{X}$ is the lapse of the locally non-rotating frame and $\mathcal{Y}\cos\xi$ the Doppler term from the rotation of that frame relative to infinity. $\mathcal{Y}$ vanishes for $a=0$, which leaves $g=\delta\sqrt{1-1/r}$; the explicit expressions are given by \citet{Loktev2024}, and written with $\cos\xi'$ this is Eq.~C13 of \citet{2005ApJS..157..335L}.
With Eqs.~\eqref{eq:cospsi}--\eqref{eq:redshift} the entire integrand of Eq.~\eqref{eq:diskint} is an algebraic function of $(r,\varphi)$ at fixed $(i,a)$, so the transport needs no geodesic integration.

For a spinning hole the method combines Kerr and Schwarzschild quantities.
The Kerr metric supplies $\risco$, the dissipation profile $f(r,a)$, the orbital velocity $\beta$, the factors $\mathcal{X}$ and $\mathcal{Y}$ in $g$, and the radial factor $1/\sqrt{\mathcal{D}}$ of the area element.
The bending $\alpha(\psi)$, the lensing factor $\mathcal{L}$, the photon direction $\uvec{k}_0$, the emission angle $\zeta$ and the rotation $\chi^{\rm GR}$ are Schwarzschild quantities, so the bending and the PA rotation omit frame dragging; $\cos\xi$, $\delta$, $\chi^{\rm SR}$ and $g$ as evaluated combine the Kerr $\beta$ with the Schwarzschild $\uvec{k}_0$.
The approximation is not an expansion in $a$, since the trajectories omit frame-dragging terms of the same order as terms kept in $\beta$ and $\mathcal{Y}$.
Its justification is empirical (see below), and it works because for a thin disk the spin acts mostly through the ISCO and the disk structure.

The product of the area element, $\cos\zeta$ and $\mathcal{L}$ in Eq.~\eqref{eq:diskint} is the Jacobian between the disk coordinates $(r,\varphi)$ and the image plane.
In Schwarzschild it is exact, with the proper area $r\,\rmd r\,\rmd\varphi/\sqrt{1-1/r}$.
In Kerr $\mathcal{L}$ has no closed form, and the area that goes with an approximate $\mathcal{L}$ is part of the approximation.
If the rays are taken as a Schwarzschild map, the consistent element is the Schwarzschild one.
The Kerr proper area $r\sqrt{\mathcal{A}/\mathcal{D}}\,\rmd r\,\rmd\varphi$, with $\mathcal{A}=1+(r+1)a^2/4r^3$, belongs with local quantities taken in the locally non-rotating frame, as $\beta$ and $g$ are.
\artpol\ keeps the Kerr radial factor $1/\sqrt{\mathcal{D}}$ and the circumference $2\pi r$, which with planar trajectories is the one consistent with $\mathcal{L}$.\footnote{The three elements differ appreciably only near the ISCO, where the stress-free disk emits little, and they rescale $I$, $Q$ and $U$ of an annulus alike.
Between 2 and 8~keV, for $a\le0.94$ at $i=30^\circ$ and $70^\circ$, replacing the element of \artpol\ by either alternative changes the flux by less than $4\%$, the PD by less than $0.02\%$ and the PA by less than $0.6^\circ$.}

\begin{figure}[t]
\centering
\includegraphics[width=\textwidth]{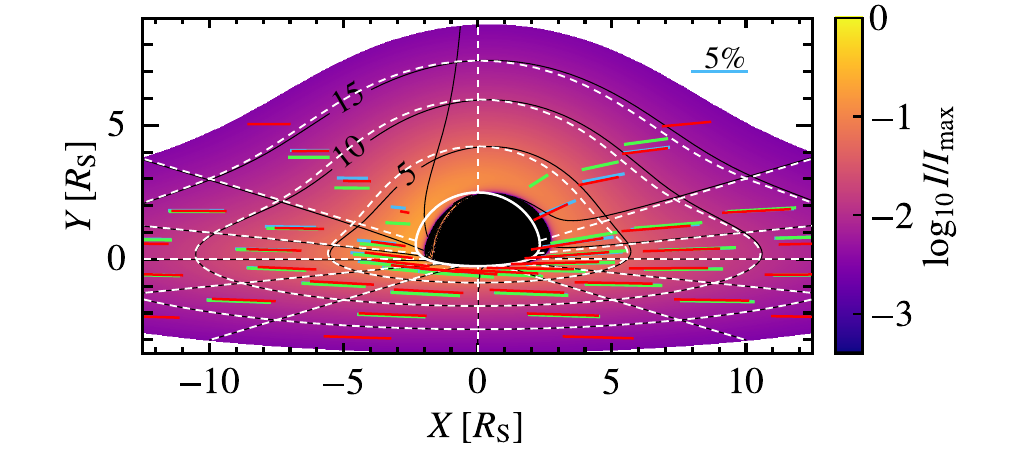}
\caption{Explicit transport against Kerr ray tracing for a thermal disk with
$a=0.8$ seen at $i=80^\circ$. Underneath, the bottom-right panel of Fig.~4 of
\citet{Loktev2024}, reproduced under the Creative Commons Attribution 4.0
licence (CC BY 4.0): the intensity
image and the grid of constant $r$ (5, 10 and 15~$R_{\rm S}$) and $\varphi$
(every $30^\circ$) from exact ray tracing (black lines), with the local
polarization from ray tracing (green) and from \artpol\ (blue). On top: the same
grid (white dashed), the image of the ISCO (white) and the polarization (red)
from the mapping of Section~\ref{ssec:artpol}; the red sticks reproduce the
published blue ones. Stick length is proportional to
the local PD. Away from the hole the grids and the polarization agree. Close to
it the exact lines of constant $\varphi$ are dragged in the sense of rotation and
the image of the ISCO is displaced, which planar trajectories cannot reproduce.}
\label{fig:artpolkerr}
\end{figure}

\citet{Loktev2024} tested the construction against exact ray tracing in Kerr (using the \textsc{arcmancer} code, \citealt{PMN18}).
The deviations are systematic, they grow with spin, energy, and inclination, and they are largest for trajectories that pass behind the hole, where frame dragging is strongest and Eq.~\eqref{eq:lensing} least accurate (Fig.~\ref{fig:artpolkerr}).
Where the flux is within a factor of ten of its peak, the errors are below $10\%$ in flux, $0.2\%$ (absolute) in PD and $1^\circ$ in PA for $a\le0.5$, and reach $20\%$, $0.5\%$ and $6^\circ$ for $a=0.8$--$0.94$ at $i=80^\circ$ (the difference panels of Fig.~5 of \citealt{Loktev2024}).
These are below the statistical errors of most soft-state IXPE measurements, but comparable to them for the brightest sources, where the 2--8~keV PD is known to $\pm0.1$--$0.2\%$ (4U~1630$-$47, \citealt{Ratheesh2024};
Cygnus~X-1, \citealt{Steiner2024}).
Since they are systematic and grow toward the inner disk, they bias the energy slope rather than scatter about it, and they grow on the Wien tail.
Their effect on the integrated polarization is limited, because the largest PA errors occur where $\cos\zeta'\to1$ and the local PD of Eq.~\eqref{eq:pes} is small, so they carry little polarized flux, and because the largest ring errors sit at $\risco$, where the zero-torque emissivity vanishes.
In fits that take the spectral shape from a separate model and fit only $Q/I$ and $U/I$ (Section~\ref{sec:examples}), a flux error common to $I$ and $Q$ cancels, and only the part that moves weight between inner and outer annuli affects the result.

Higher-order images, seen through the gap between the ISCO and the horizon, carry less than $0.5\%$ of the flux for $a\le0.95$ and $i\le80^\circ$ \citep{Loktev2024}.
They are strongly polarized, and their share of the polarized flux has not been quantified.
In numerical comparisons the outer radius must be large: with $r_{\rm out}\sim100$ ($200r_{\rm g}$) the strongly polarized secondary image of the disk rim becomes visible, while in a real disk it is hidden \citep{Loktev2024}.
The image positions computed from the Schwarzschild impact parameter carry a negligible radial error.
The visible azimuthal shift of the inner image relative to Kerr ray tracing is caused by the frame dragging, which the method omits.

The comparison concerns only the transport of the direct emission.
Both calculations stop each ray at its first intersection with the disk, so returning radiation is absent from the comparison by construction.
It can be added in the same scheme, since in Schwarzschild a ray from one part of the disk to another is also planar, but only approximately: Eq.~\eqref{eq:bending} relates the emission angle to the deflection for a ray that escapes to infinity, a disk-to-disk ray needs the corresponding relation between two finite radii, and the spins at which returning radiation matters, $a\gtrsim0.9$, are those at which the Schwarzschild paths are least accurate.

One image takes $\sim0.01$~s and one polarized spectrum $\sim0.05$~s on a laptop core, against $\sim10^3$~s for a $400\times400$ image with exact ray tracing \citep{Loktev2024}, so a posterior exploration with $10^5$--$10^6$ evaluations takes between about one and fourteen hours on one core.
Python and Julia implementations of the calculation in the box below, and the scripts that produce Figs.~\ref{fig:synchdisk}, \ref{fig:funnel} and \ref{fig:nssl} and Table~\ref{tab:exampleA}, are available at
\url{https://github.com/belliavesha/artpol}.

\begin{svgraybox}
\textbf{Evaluating Eq.~\eqref{eq:diskint} with the explicit transport} (radii in $\rs$).
For given $(i,a)$ and photon energy $E$:
\begin{enumerate}
\item Grid in $\log r$ from $\risco$ to $r_{\rm out}$ ($r_{\rm out}=3000$, or $6000r_{\rm g}$, reproduces the spectrum down to $E\sim0.01kT_*$), uniform in $\varphi$.
About 30 logarithmic rings and 32 azimuths keep the PD within $0.04\%$ (absolute) and the PA within $0.2^\circ$ in the 2--8~keV band for $a\le0.94$ and $i\le80^\circ$, and $40\times48$ gives $0.004\%$ and $0.06^\circ$.
Either grid takes under a millisecond for six energies, so speed is no reason to use a coarser one.
A finer grid gains nothing where the approximation itself is less accurate, as at $a=0.8$ and $i=80^\circ$ (Section~\ref{ssec:artpol}).
\item At each element: $\beta$ from Eq.~(1) of \citet{Loktev2024} with footnote~\ref{fn:beta}, $\risco$ from \citet{1972ApJ...178..347B}, and $T_{\rm eff}$ (Eq.~\ref{eq:temp}) with $f(r,a)$ from Eq.~(3.191) of \citet{KFM08}; $\cos\alpha$ and $\mathcal{L}$ (Eqs.~\ref{eq:bending}--\ref{eq:lensing}); $\uvec{k}_0$, $\cos\zeta$, $\delta$ and $\cos\zeta'$ (Eqs.~\ref{eq:k0}--\ref{eq:doppler}).
\item $g$ (Eq.~\ref{eq:redshift}, with $\mathcal{X}$ and $\mathcal{Y}$ from Eqs.~(41)--(42) of \citealt{Loktev2024}) and $E'=E/g$; $\chi^{\rm GR}$ and $\chi^{\rm SR}$ (Eqs.~\ref{eq:chiGR}--\ref{eq:chiSR}) with a two-argument arctangent.
\item The local vector $\vec{I}'_{E'}(\zeta')$ (Eqs.~\ref{eq:localstokes}, \ref{eq:aes}, \ref{eq:pes}), weighted by $g^3\mathcal{L}\cos\zeta\,r/\sqrt{\mathcal{D}}$ and rotated by $\mathbf{M}(\chi^{\rm tot})$; sum over the grid.
\item $p=(F_Q^2+F_U^2)^{1/2}/F_I$, $\chi=\tfrac12\,{\rm atan2}(F_U,F_Q)$.
\end{enumerate}
Checks: for $r\to\infty$ and $\beta\to0$ the result must be $p=p_{\rm es}(i)$ with $F_Q<0$ and $F_U=0$ (Section~\ref{ssec:flatdisk}).
For $\beta=0$ and finite $r$ the disk is symmetric under $\varphi\to-\varphi$, which reverses $U$, so $F_U$ must vanish; a nonzero $F_U$ signals a sign error in $\chi^{\rm GR}$.
\end{svgraybox}

\subsection{Other analytic and semi-analytic routes}
\label{ssec:alternatives}

The oldest alternative to the explicit formulae is to precompute the relativistic transport instead of approximating it.
\citet{Cunningham1975} introduced the transfer function that maps an emission point on a Kerr disk to its observed redshift and solid angle; tabulating it once and interpolating during a fit gives the exact relativistic flux of the direct emission, including frame dragging.
The continuum-fitting disk model \textsc{kerrbb}
\citep{2005ApJS..157..335L} is built this way, and \citet{LiNarayanMcClintock2009} extended it to polarization, adding a Chandrasekhar scattering atmosphere and Walker--Penrose transport to predict a disk PD that rises from zero face-on to about $5\%$ edge-on, after reducing the local PD by the ratio of scattering to total opacity to mimic absorption (Section~\ref{ssec:chandra}).
The KY codes \citep{Dovciak2004} tabulate the transfer functions, including the change of the polarization angle, once per $(a,i)$ and keep the local emission as a free function, so inside a fit they are as fast as an analytic model; they are the basis of the \textsc{kyn} models of Chapter~8.
Transfer functions of this kind follow photons from the disk to the observer only, so they contain no returning radiation by construction \citep{SchnittmanKrolik2009}.
Returning radiation needs separate disk-to-disk tables (the \textsc{kynbbrr} model of Chapter~8, or the return transfer functions of \citealt{Niedzwiecki2025}) or emitter-to-observer Monte Carlo transfer functions, which \citet{SchnittmanKrolik2009} found to be faster than direct Monte Carlo by more than a factor of $10^4$.
The explicit Schwarzschild formulae, on the other hand, need no new tabulation and no convergence study for a new local model, velocity field or geometry, and the dependence on each parameter stays visible.

At the other extreme, the geodesics are kept exact and still analytic.
The Kerr null geodesic equation is separable and integrable in elliptic integrals, and \citet{GrallaLupsasca2020} give the complete set of trajectories in closed form as explicit functions of the conserved quantities, in terms of Legendre elliptic integrals and Jacobi elliptic functions; the adaptive scheme \textsc{aart}
\citep{AART} is built on these expressions.
This restores frame dragging exactly and is far faster than integrating the geodesic step by step, but the expressions are heavier, the classification of radial and angular root cases is intricate, and the Walker--Penrose constant is still needed to carry the polarization along each geodesic.

The closest relatives of \artpol\ combine an approximate bending relation with an exact rotation.
\citet{Narayan2021} computed polarized images of a synchrotron ring around a Schwarzschild hole from the bending formula of \citet{B02} and the Walker--Penrose constant, and \citet{Gelles2021} extended this to Kerr with semi-analytic geodesics.

For a Keplerian equatorial disk away from maximal spin the explicit Schwarzschild formulae are the cheapest option that is accurate to the statistical errors of most IXPE measurements (Section~\ref{ssec:artpol}), and the cheapest to modify.
Tabulated Kerr transfer functions are the better choice near maximal spin or when one geometry is fitted many times.
The elliptic-function route is worth its cost for emission near a rapidly spinning hole, on or off the equatorial plane, where frame dragging cannot be dropped.

\begin{figure}[t]
\centering
\includegraphics[width=\textwidth]{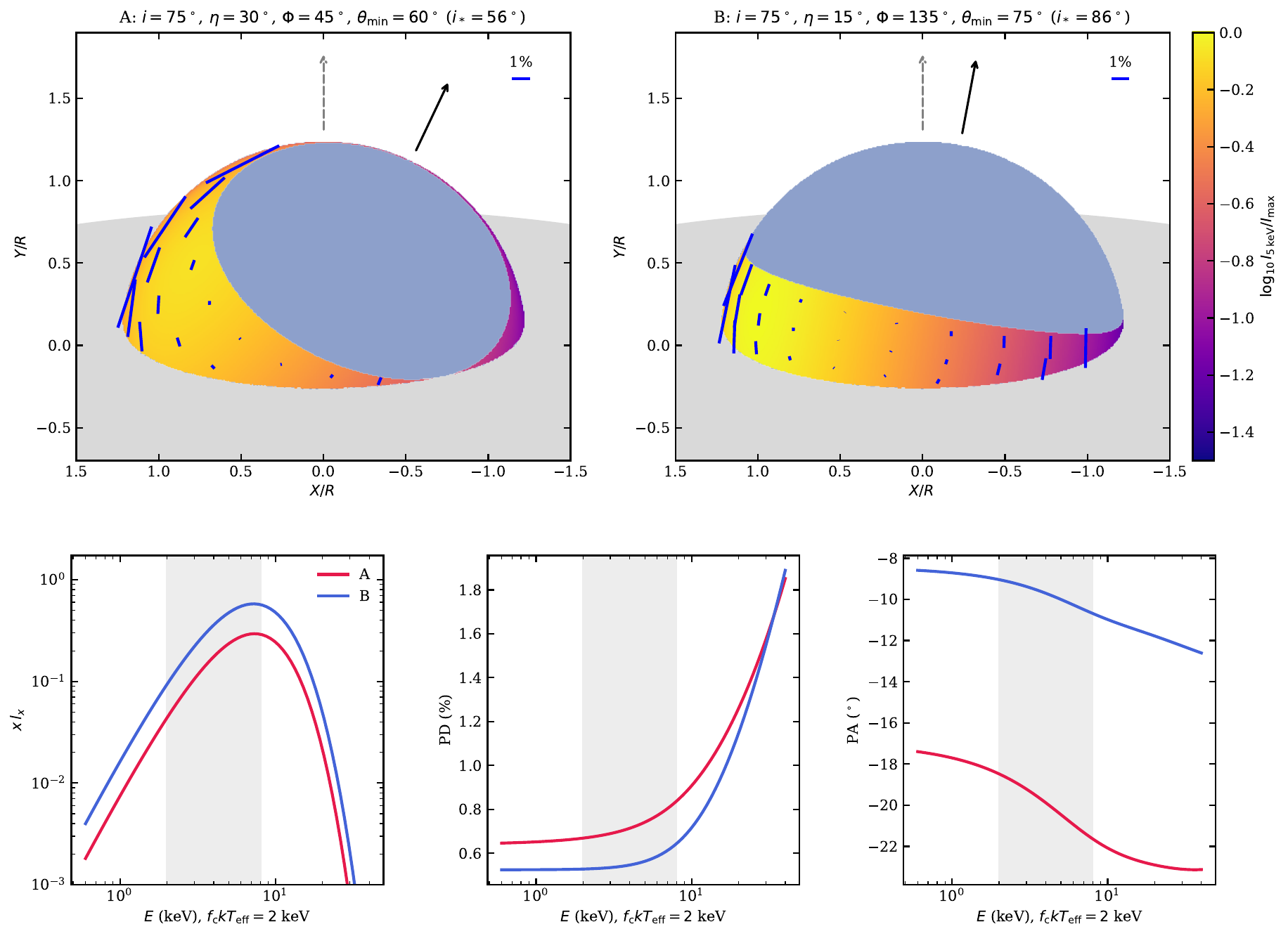}
\caption{Spreading layer on a neutron star whose spin axis is tilted by $\eta$
from the orbital axis, at orbital inclination $i=75^\circ$. (a) $\eta=30^\circ$,
spin-axis azimuth $\Phi=45^\circ$; (b) $\eta=15^\circ$, $\Phi=135^\circ$. The
layer covers latitudes within $\eta$ of the stellar equator, rotates at up to
$0.35c$, and emits as the atmosphere of Section~\ref{ssec:chandra} with
$f_{\rm col}kT_{\rm eff}=2$~keV; $\rs/R=0.34$. Images at 5~keV with polarization
sticks; solid arrow: projected spin axis, dashed: projected orbital axis; an
opaque disk in the orbital plane hides the lower hemisphere. Right: PD and PA,
the latter from the projected orbital axis; IXPE band shaded. After
\citet{Bobrikova2026}.}
\label{fig:nssl}
\end{figure}

For neutron stars the explicit Schwarzschild formulae were in use before they were applied to disks.
\citet{VP04} computed polarized pulse profiles of hot spots on spherical stars with Schwarzschild bending, including the PA rotation caused by the stellar rotation and by light bending.
The relativistic rotating vector model \citep[Chapter~11]{poutanen20} is the present form of that calculation, and it was used for the first polarization detection of an accreting millisecond pulsar \citep{Papitto2025}.
For rapidly rotating stars the oblate-Schwarzschild approximation \citep{MLC07} replaces the bending formula and was combined with the explicit rotation by \citet{Loktev20}.
The same formulae have been applied to Comptonization in the accretion shocks of accreting millisecond pulsars \citep{Bobrikova2023}, to the spreading layer of weakly magnetized stars \citep{Bobrikova2025}, to non-magnetized central compact objects \citep{Suleimanov2023}, and to scattering in the accretion funnel \citep{Ahlberg2024}.
\citet{Bobrikova2026} extended the spreading-layer calculation to a star whose spin axis is tilted from the orbital axis, with an opaque disk in the orbital plane.
Bending follows \citet{B02} and the PA the formulae of \citet{poutanen20}, plus the angle between the projected spin and orbital axes.
The tilt turns the PA away from the projected orbital axis, by about $20^\circ$ and $10^\circ$ in the two configurations of Fig.~\ref{fig:nssl}, with little energy dependence, while the PD in the IXPE band stays below $1\%$ (Fig.~\ref{fig:nssl}).

\section{A worked example}
\label{sec:examples}

This section follows one case through the three steps: the thermal disk of \citet{Loktev2024}, for which the explicit transport has been compared with exact ray tracing.
Its qualitative behavior was described in Sections~\ref{ssec:flatdisk} and~\ref{ssec:artpol}.
The numbers given here are mainly a reference for readers who implement the method, or who want to check whether a measured PD and PA are compatible with a bare scattering disk.

In the example below we assume a stationary, geometrically thin, optically thick disk in the equatorial plane, Keplerian down to the ISCO with zero torque there, a conservative semi-infinite scattering atmosphere at every radius with $f_{\rm col}=1.7$, and vacuum transport of the direct emission only, so returning radiation, higher-order images and coronal scattering are left out.
The local model is then Eqs.~\eqref{eq:aes}--\eqref{eq:pes}, the transport is the explicit one of Section~\ref{ssec:artpol}, and the disk integral \eqref{eq:diskint} returns $p(E)$ and $\chi(E)$ for a given inclination and spin.
At low energies the flux comes from the outer disk and the PD is the Newtonian value $p_{\rm es}(i)$ of Section~\ref{ssec:flatdisk}, with the PA perpendicular to the projected axis.
Toward higher energies the inner annuli take over.
There the PA of each element is turned by $\chi^{\rm GR}+\chi^{\rm SR}$, by an amount that changes around the ring, and lensing and aberration move the emission angle away from $i$ by different amounts on different sides of the hole.
The rotated contributions partly cancel, so the PD of the direct emission falls below $p_{\rm es}(i)$ already near the thermal peak and the PA turns away from its low-energy value \citep{ConnorsPiranStark1980,Dovciak2008,SchnittmanKrolik2009}.
The turn is largest at low inclination, where the PD is smallest \citep{SchnittmanKrolik2009}.
At fixed inclination it grows with how deep the inner edge reaches, that is with the spin through the ISCO.
At low inclination the PD keeps falling through the IXPE band.
At high inclination it reaches a minimum just above the peak and then rises slowly \citep{Dovciak2008}, for the disk of Table~\ref{tab:exampleA} already between 4 and 8~keV.
Figure~5 of \citet{Loktev2024} shows these spectra for $i=30^\circ$, $60^\circ$ and $80^\circ$ and spins from $-1$ to $0.94$, together with exact ray tracing.
\citet{Loktev2022} used the same Schwarzschild transport with a Newtonian temperature profile; their polarization spectra resemble those of a relativistic disk with $a\approx0.2$ \citep{Loktev2024}.

Table~\ref{tab:exampleA} gives the numbers in the IXPE band for the disk of Fig.~5 of \citet{Loktev2024}.
For $a=0.8$ the PA at 8~keV is turned by $60^\circ$ at $i=30^\circ$ and by $9^\circ$ at $i=80^\circ$, and at 2~keV the PD is already about half of $p_{\rm es}(i)$ at both inclinations.
At $i=80^\circ$ \artpol\ overestimates this turn by about $3^\circ$ (ray tracing gives $84.2^\circ$), so there the exact value has to come from ray tracing.

\begin{table}[t]
\caption{PD and PA of the direct emission of a thermal Kerr disk at three
energies, computed with the explicit transport of Section~\ref{ssec:artpol} for
the disk of Fig.~5 of \citet{Loktev2024}: $M=10\,M_\odot$, $f_{\rm col}=1.7$,
$r_{\rm out}=3000$, and $kT_*\approx1.29$~keV in Eq.~\eqref{eq:temp}, so 2, 4
and 8~keV correspond to $E/kT_*\approx1.6$, 3.1 and 6.2 in that figure. The PA is
measured from the projected disk axis; $90^\circ$ is perpendicular to it. The
last column is the Newtonian value $p_{\rm es}(i)$ of Eq.~\eqref{eq:pes},
independent of energy. Several 8~keV entries for $a\le0.5$ lie below $10^{-3}$
of the peak of $EF_E$, outside the range where the accuracy of
Section~\ref{ssec:artpol} is quoted. Returning radiation is not included.}
\label{tab:exampleA}
\begin{tabular}{L{0.9cm}L{0.6cm}L{2.0cm}L{2.0cm}L{2.0cm}L{1.6cm}}
\hline\noalign{\smallskip}
$i$ & $a$ & 2 keV & 4 keV & 8 keV & Newtonian \\
 & & PD, PA & PD, PA & PD, PA & PD \\
\noalign{\smallskip}\hline\noalign{\smallskip}
$30^\circ$  & 0    & $0.19\%$, $80.6^\circ$ & $0.13\%$, $64.6^\circ$ & $0.11\%$, $52.3^\circ$ & $0.4\%$ \\
            & 0.5  & $0.18\%$, $78.2^\circ$ & $0.13\%$, $56.4^\circ$ & $0.13\%$, $40.7^\circ$ &  \\
            & 0.8  & $0.18\%$, $75.6^\circ$ & $0.15\%$, $48.9^\circ$ & $0.16\%$, $30.5^\circ$ &  \\
$80^\circ$  & 0    & $3.85\%$, $89.0^\circ$ & $3.95\%$, $87.9^\circ$ & $4.19\%$, $87.4^\circ$ & $6.0\%$ \\
            & 0.5  & $3.32\%$, $88.5^\circ$ & $3.28\%$, $86.6^\circ$ & $3.48\%$, $85.6^\circ$ &  \\
            & 0.8  & $2.78\%$, $87.4^\circ$ & $2.55\%$, $83.8^\circ$ & $2.61\%$, $81.3^\circ$ &  \\
\noalign{\smallskip}\hline
\end{tabular}
\end{table}

This baseline can be compared directly with the IXPE soft-state measurements.
In the published analyses the polarization model is rarely fitted to Stokes $I$.
Usually the broadband spectrum is fitted first and its shape is frozen, and then $Q$ and $U$, or $q=Q/I$ and $u=U/I$, are fitted with only the position angle $\Omega$ of the projected axis (Section~\ref{ssec:frames}) and the polarization-specific parameters free \citep{Marra2024,Svoboda2024,Steiner2024}.
The fitting of $I$, $Q$ and $U$ in XSPEC is described in Chapters~2 and~3.
LMC~X-3, with a PD of $3.1\pm0.4\%$ (2--8~keV, model independent), is consistent with a low-spin scattering disk \citep{Svoboda2024}.
In Cygnus~X-1 \citep{Steiner2024}, 4U~1957+115 \citep{Marra2024} and GRS~1739$-$278 \citep{Zhao2025} the PD rises with energy, which the direct emission of this model does not do, and the published fits attribute the rise to returning radiation from a rapidly spinning hole, although this interpretation is disputed (Section~\ref{ssec:reflection}).
A PD rising with energy can also come from the local model itself, through inelastic scattering in the disk atmosphere \citep{Marra2025} or through Faraday depolarization below the thermal peak (Section~\ref{ssec:chandra}). 4U~1630$-$47 is polarized at $8.32\pm0.17\%$, rising from about $6\%$ at 2~keV to about $10\%$ at 8~keV \citep{Ratheesh2024}.
A conservative-scattering disk cannot reproduce this PD at an inclination compatible with the absence of eclipses.
\citet{Ratheesh2024} preferred a partially ionized atmosphere outflowing at about half the speed of light.
A misaligned inner disk seen nearly edge-on would also do, and scattering in an equatorial wind adds a polarized component \citep{Nitindala2025}, although a thermal-radiative wind lowers the PD (Section~\ref{ssec:reflection}).
No soft-state source has so far shown a significant rotation of the PA across the IXPE band, and the spin constraints published to date come from the energy dependence of the PD.

The same steps apply to a Comptonizing corona, with the tabulated slab vector of Section~\ref{ssec:compton}
\citep{PS96,Poutanen2023} as the local model and the slab footprint above the inner disk as the geometry.
\citet{Ingram2023} did this for the Seyfert galaxy IC~4329A with the bending approximation of \citet{Poutanen2020bending} and found very good agreement with the Monte Carlo code \textsc{monk} (Chapter~9;
\citealt{Ursini2022}) at low inclination and some discrepancies at high inclination.
The PD is then set mostly by the slab optical depth and the outflow velocity.
The PA rotation with energy is set, as for the disk, by how much emission comes from near the hole, and it is large only when much of the coronal emission comes from $r\lesssim2$ ($4r_{\rm g}$) of a rapidly spinning hole \citep{SchnittmanKrolik2010,Niedzwiecki2025}.

\section{Limitations and outlook}
\label{sec:outlook}

The explicit transport follows direct emission only, and returning radiation is not yet part of the published analytic work (Section~\ref{ssec:artpol}).

Restoring frame dragging exactly means using the Kerr geodesics.
In closed form \citep{GrallaLupsasca2020} these are still cheap to evaluate, and slow-rotation schemes exact to first order in $a$ exist \citep{NP18}, so a correction that keeps most of the speed seems feasible, but it has not yet been worked out for polarization.

Several local models go beyond the conservative atmosphere and change step 1: photon-starved plunging flows \citep{Mummery2024,Chan2025}, partially ionized atmospheres \citep{Taverna2021,Ratheesh2024,Marra2025}, and Faraday rotation inside the emitting layer \citep{Davis2009,Krawczynski2026}.
They are available only as tables or approximations.
Bulk Comptonization by disordered motions, in turbulence or in chains of reconnection plasmoids \citep{Groselj2023,Sridhar2021,Nattila2024}, has no local Stokes vector yet, because the radiative particle-in-cell studies have so far reported spectra only.

For a variable source, a static model can at best be evaluated phase by phase.
The harmonic description of Section~\ref{ssec:orbital} assumes optically thin single scattering; non-axisymmetric, optically thick reflectors need the full integral \citep{Ahlberg2025}.
Polarization modulated with the phase of a quasi-periodic oscillation was predicted for a precessing inner flow \citep{Ingram15,IngramDoneFragile2009}, and Chapter~13 shows the PA modulation of a precessing torus from a GRMHD simulation.
The first phase-resolved measurement, for Swift~J1727.8$-$1613, found no modulation of PD or PA \citep{Zhao2024qpo}.
The explicit formulae are cheap enough to be re-evaluated per phase.
Warped disks with a prescribed tilt profile can be treated in the same way (Section~\ref{ssec:extended}), unlike warps whose shape has to be solved for, as in the Bardeen--Petterson problem \citep{BardeenPatterson1975}.

Spin, inclination and optical depth shape the flux spectrum as well as the polarization.
In the fitting practice described in Section~\ref{sec:examples} the spectrum is frozen.
A joint fit with one set of parameters would use both constraints, but it requires an analytic model whose flux is as accurate as its polarization.

Above 10~keV, hard X-ray polarimetry, from XL-Calibur (Chapter~18) now and from larger missions later, reaches the reflection hump, and reflection becomes a polarized component in its own right.
Klein--Nishina corrections to the scattering, already non-negligible near $50$~keV, add to the thermal departures from the Rayleigh matrix discussed in Section~\ref{ssec:compton}, while the transport stays the same.
A larger collecting area also tightens the accuracy required of the transport (Section~\ref{ssec:artpol}).

\section{Summary}
\label{sec:summary}

We have treated an analytic polarization model as a calculation in three parts: a local Stokes vector, an integration over the source geometry, and a relativistic transport to the observer.
In most mechanisms the sign of the local polarization follows from single scattering.
The electron-scattering atmosphere, with its $11.7\%$ limb polarization and the fitted forms \eqref{eq:aes}--\eqref{eq:pes}, serves for the thermal disk and, with less justification, for the plunging region;
Comptonization in static and outflowing slabs, reflection and wind scattering, and synchrotron emission each need their own local vector.
In the geometric integration \eqref{eq:diskint} a static flat disk reproduces the local Chandrasekhar polarization at the inclination, in the disk plane, and relativistic rotation depolarizes it.
Slabs and warps leave their own signatures, and scattering in a binary adds orbital modulation.
With the explicit position-angle rotation, Eqs.~\eqref{eq:chisplit}--\eqref{eq:chiSR}, the transport can be evaluated without tracing a geodesic.
In \artpol, one realization of this scheme, the explicit transport of direct emission from equatorial matter is accurate to $0.2\%$ in PD and $1^\circ$ in PA for $a\le0.5$, and to $0.5\%$ and $6^\circ$ up to $a\simeq0.94$ at $i=80^\circ$, where the flux is within a factor of ten of its peak, at a speed over four orders of magnitude above exact ray tracing \citep{Loktev2024}.
Returning radiation can be added to it only approximately and is at present taken from disk-to-disk tables or Monte Carlo transfer.
Frame dragging near maximal spin and strongly off-equatorial emission around a spinning hole need tabulated Kerr transfer or the closed-form Kerr geodesics of Section~\ref{ssec:alternatives}.

\begin{acknowledgement}
The author thanks Dr Alexandra Veledina and Dr Adam Ingram for the opportunity to contribute to this volume, for helpful discussions, and for their encouragement.
Commercially available large language models were used to aid in translating, clarifying, revising, abridging, proofreading and polishing the text.
The author takes full responsibility for the content.
\end{acknowledgement}

\bibliographystyle{plainnat}
\bibliography{ref}

\end{document}